\documentclass[aps,prl,reprint,amsmath,amssymb,nofootinbib,longbibliography,floatfix]{revtex4-2}
\usepackage{graphicx}
\usepackage{tikz}
\usepackage{fix-cm}
\definecolor{cold}{HTML}{095890}
\definecolor{hot}{HTML}{B44020}
\definecolor{ink}{HTML}{142F42}
\definecolor{mint}{HTML}{067967}
\definecolor{guide}{HTML}{CBD6DC}

\newcommand{\X}{\mathcal X}

\newcommand{\ee}{\mathrm e}

\newcommand{\kb}{k_{\mathrm B}}
\newcommand{\lead}[2][.]{\par\emph{#2#1---}}
\newcommand{\plotstyle}{\sffamily\fontsize{7.2}{8.2}\selectfont}
\tikzset{diagram/.style={x=1mm,y=1mm,font=\plotstyle,text=ink,line join=round,line cap=round,
  every node/.style={inner sep=.5pt}},
  axis/.style={draw=ink,line width=.38pt},gridline/.style={draw=guide,line width=.32pt}}

\tikzset{
  lattice edge/.style={draw=guide!80!ink,line width=.38pt},
  up site/.style={draw=ink!50,fill=white,line width=.43pt},
  down site/.style={draw=mint!80!ink,fill=mint,line width=.4pt},
  inside edge/.style={draw=mint,line width=1.15pt},
  broken edge/.style={draw=hot,line width=.85pt},
  candidate site/.style={draw=cold,fill=white,line width=.85pt},
  candidate edge/.style={draw=cold,line width=.72pt,dash pattern=on 1.8pt off 1.4pt},
  subfigure title/.style={font=\plotstyle\bfseries}
}
\newcommand{\spinGrid}[2]{%
  \foreach \col in {0,...,#1}\draw[lattice edge] (\col,0)--(\col,#2);
  \foreach \row in {0,...,#2}\draw[lattice edge] (0,\row)--(#1,\row);
  \foreach \col in {0,...,#1}\foreach \row in {0,...,#2}
    \filldraw[up site] (\col,\row) circle[radius=.53mm];
}
\newcommand{\downSites}[1]{%
  \foreach \col/\row in {#1}\filldraw[down site] (\col,\row) circle[radius=.96mm];
}
\newcommand{\markCuts}[1]{%
  \foreach \col/\row in {#1}
    \draw[broken edge] (\col,\row) ++(-.61mm,-.61mm)--++(1.22mm,1.22mm);
}

\renewcommand{\bibliography}[1]{}
\begin{document}
\title{Exact Bounds Reveal Temperature Ambiguity\\in the Linear Response of Ising Ferromagnets}

\author{Jue Hou$^{a,b}$}

\author{Zhe-fei Yu$^{c}$}
\thanks{Corresponding author: yuzhefei@ucas.ac.cn}

\affiliation{$^a$School of Physics \& Shing-Tung Yau Center, Southeast University, Nanjing 211189, P. R. China}
\affiliation{$^b$Department of Mathematics, King’s College London, The Strand, London WC2R 2LS, UK}
\affiliation{$^c$Kavli Institute for Theoretical Sciences (KITS), University of Chinese Academy of Sciences, Beijing 100190, China}

\begin{abstract}

At a fixed exchange coupling, we find that two states of an Ising ferromagnet in different magnetic fields and temperatures can have identical uniform linear response matrices. In particular, for the square lattice, such pair of states  exists uniquely for any sufficiently large temperature ratio.  
In the absence of a closed-form free energy for the Ising ferromagnet in a nonzero magnetic field, we obtain these results using rigorous, convergent closed-form upper and lower bounds on the free energy and its derivatives. Based on this approach, we show that the quadratic responses of matched states can have opposite signs. We trace this contrast to local spin excitations that share the same exchange energy yet carry distinct response weights. The principle could be extended to other lattices.

\end{abstract}
\maketitle
\setlength{\emergencystretch}{1em}

\lead{\textbf{Introduction}}
How much can the response of a many-body system to weak perturbations reveal about its thermodynamic state~%
\cite{mZhou2011,mPuglisi2017,mMehboudi2019}? Consider a ferromagnet in which most spins point along a common direction. Exchange interactions can sustain this alignment in a weak magnetic field at low temperatures~%
\cite{mFriedli2017,mDuminilCopin2023}, while a sufficiently strong field can yield the same magnetization at high temperatures. A natural way to distinguish these two origins of spin alignment is to vary the exchange coupling and the magnetic field independently~%
\cite{mRotskoff2015} and observe the resulting response.

Linear response is a primary probe of internal correlations and collective fluctuations in many-body systems, even when such structure is not directly apparent in macroscopic averages~%
\cite{mHauke2016,mGeier2022,mMontenegro2025}. This intuition rests on the fluctuation--dissipation theorem~%
\cite{mKubo1966,mMarconi2008}, which links a system's response to weak external perturbations to its intrinsic equilibrium fluctuations~%
\cite{mSanner2011,mHartke2020,mPasqualetti2024}. In an Ising ferromagnet, the magnetic field couples to the total spin while the exchange interaction couples to the sum of nearest-neighbor spin products. A given number of flipped spins admits distinct spatial arrangements and exchange energies~%
\cite{mSykes1965}, allowing magnetic field and exchange coupling to probe complementary microscopic information. Their direct and cross responses measure the corresponding fluctuations and covariance, and are governed by second derivatives of the free energy~%
\cite{mProkopenko2011,mMastromatteo2011,mDeger2020}. Together, these responses constitute the linear response of the system.

This raises the question of whether the linear responses to variations in the exchange coupling and magnetic field can determine the thermodynamic state~%
\cite{mSessak2009,mRicciTersenghi2012,mNguyen2017,mGhosal2020}. 
At first glance, the state would appear uniquely determined, as there are more independent response coefficients than state parameters.
Whereas strict convexity guarantees a one-to-one correspondence between the first derivatives and thermodynamic states~%
\cite{mGriffithsRuelle1971,mWainwright2008,mAnshu2021}, we find that no such correspondence holds for the second derivatives, i.e., the linear responses.
When distinct states yield identical linear responses, a natural question is how far apart those states can be.
Addressing this question also presents a theoretical challenge.
For the \(2d\) square-lattice Ising model in a general magnetic field~%
\cite{mFonseca2003,mMangazeev2010}, no closed-form free energy is known comparable to Onsager's zero-field solution %
\cite{mOnsager1944}.
In general, perturbative expansions carried to finite order are insufficient to fully characterize the underlying physics~%
\cite{mRigol2007,mTang2013}.

In this Letter, we establish sequences of rigorous, closed-form upper and lower bounds on the reduced free energy density and its mixed derivatives. For each term in the sequences, the bounding functions require only finitely many exact local expansion coefficients, and both sequences converge to the same limit. On the infinite square lattice, we show that every sufficiently large temperature ratio selects a unique pair of states with identical linear responses. These responses select a common perturbation direction along which the density of adjacent down-spin pairs has a local minimum in the cold state and a local maximum in the hot state. We trace this contrast to local spin excitations that share the same exchange energy yet carry distinct response weights. Finally, we show how lattice geometry constrains the coincidence of linear responses. Among hypercubic lattices, only the square lattice allows pairs of states with arbitrarily large temperature ratios to share identical linear responses. This phenomenon also occurs on the square-octagon and decorated diamond lattices, where an applied magnetic field can compensate for differences in exchange energy.

\lead{\textbf{Convergent bounds on the free energy and its derivatives}}
We consider the Ising ferromagnet on a \(d\)-dimensional periodic lattice of \(N\) sites with coordination number \(q\), nearest-neighbor exchange \(J>0\), and field \(h>0\). The partition function and the reduced free energy density are
\begin{equation}
\begin{split}
& Z_N=\sum_{\{\sigma_i=\pm1\}}\exp\left(K\sum_{\langle i,j\rangle}\sigma_i\sigma_j+H\sum_i\sigma_i\right),\\
& F=-\lim_{N\to\infty}N^{-1}\ln Z_N ,
\end{split}
\label{eq:model}
\end{equation}
where \(K=\beta J\), \(H=\beta h\), \(\beta=1/(\kb T)\), \(T>0\), and \(\kb\) is Boltzmann's constant. Each bond \(\langle i,j\rangle\) is counted once. For fixed \(K,H>0\) and nonnegative integers \(a,b\), we construct bounds of order \(n\ge1\) satisfying
\begin{equation}
\begin{aligned}
&L_{ab}^{(n)}\leq \partial_K^a\partial_H^b F\leq U_{ab}^{(n)},\\
&\lim_{n\to\infty}\left(U_{ab}^{(n)}-L_{ab}^{(n)}\right)=0.
\end{aligned}
\label{eq:two}
\end{equation}
The case \(a=b=0\) gives the bounds on \(F\).

We start from the high-field expansion~%
\cite{mSykes1965}. A bond between opposite spins is called a broken bond. Relative to the all-up state, a configuration of \(k\) down spins with \(p\) broken bonds has weight \(u^pz^k\), where \(u=\ee^{-2K}\) and \(z=\ee^{-2H}\). Writing \(\widetilde F=F+qK/2+H\) and \(F^{(n)}=\widetilde F^{(n)}-qK/2-H\), we have
\[
-\widetilde F=\sum_{k=1}^{\infty}c_k(u)z^k,\quad
-\widetilde F^{(n)}=\sum_{k=1}^{n}c_k(u)z^k.
\]
Taking the logarithm cancels disconnected contributions~%
\cite{mFernandez2007}. At order \(z^k\) the remaining terms involve connected sets of at most \(k\) sites, so finite clusters determine \(c_k(u)\) in the thermodynamic limit~%
\cite{mTang2013,mPatel2017}. Since \(p\le qk\), this polynomial has degree at most \(qk\). The Lee--Yang theorem~%
\cite{mDeger2020,mLeeYang1952,mRuelle2010} gives \(\lvert c_k(u)\rvert\le1/k\) on \(0\le u\le1\). The same argument controls the truncation error in \(\ln Z_N\) at finite \(N\)~%
\cite{mBarvinok2016,mLiu2019}.

To bound mixed derivatives, note that each \(H\) derivative multiplies the \(k\)th term by \(-2k\). Since \(\partial_K=-2u\partial_u\) preserves the degree bound, Markov's polynomial inequality~%
\cite{mBorwein1995} on \([0,1]\) bounds the growth of the supremum norm by a factor \(4(qk)^2\) per \(K\) derivative. Thus
\begin{equation}
 \lvert\partial_K^a c_k(u)\rvert
\leq(4q^2)^ak^{2a-1}.
\label{eq:coeffbound}
\end{equation}
Summing the absolute bounds on the omitted terms gives
\begin{equation}
\begin{aligned}
U_{ab}^{(n)}&=\partial_K^a\partial_H^b F^{(n)}
+(4q^2)^a2^b\sum_{k=n+1}^{\infty}k^{2a+b-1}z^k,\\
L_{ab}^{(n)}&=\partial_K^a\partial_H^b F^{(n)}
-(4q^2)^a2^b\sum_{k=n+1}^{\infty}k^{2a+b-1}z^k.
\end{aligned}
\label{eq:ends}
\end{equation}
The common tail has the closed form
\begin{equation}
\sum_{k=n+1}^{\infty}k^{2a+b-1}z^k=
\begin{cases}
\displaystyle-\ln(1-z)-\sum_{k=1}^{n}\frac{z^k}{k},
& a=b=0,\\[8pt]
\displaystyle(z\partial_z)^{2a+b-1}
\frac{z^{n+1}}{1-z},
& a+b>0.
\end{cases}
\end{equation}
The lattice enters only through \(q\) and the local coefficients.

\begin{figure}[!t]
\centering

\definecolor{hot}{HTML}{D25527}
\definecolor{mint}{HTML}{00817D}
\definecolor{cold}{HTML}{064A7E}

\begin{tikzpicture}[
  diagram,
  x=22.5mm,
  y=400mm,
  ord12/.style={
    hot,solid,line width=.58pt
  },
  ord13/.style={
    mint,solid,line width=.58pt
  },
  ord14/.style={
    cold,solid,line width=.65pt
  },
  refline/.style={
    black,line width=.54pt,
    dash pattern=on 2.6pt off 1.6pt
  },
  pointer/.style={
    ->,>=stealth,
    line width=.42pt,
    shorten >=.35pt
  }
]


\def\chicurve#1#2#3{%
  \draw[#1] (3.5,#2)
    \foreach \x/\a/\b/\c in {#3}{
      .. controls ({\x+1/6},\a)
      and ({\x+1/3},\b)
      .. ({\x+.5},\c)
    };
}


\chicurve{ord12}{.223296}{%
  3.5/.236492/.245187/.249975,
  4/.254763/.255783/.254660,
  4.5/.253537/.250318/.246248,
  5/.242179/.237249/.232109,
  5.5/.226970/.221604/.216296,
  6/.210988/.205728/.200636}


\chicurve{ord12}{.193787}{%
  3.5/.208388/.218291/.224155,
  4/.230018/.231981/.231709,
  4.5/.231436/.228973/.225592,
  5/.222211/.217901/.213331,
  5.5/.208760/.203912/.199082,
  6/.194253/.189431/.184747}


\chicurve{ord13}{.217276}{%
  3.5/.230707/.239578/.244549,
  4/.249521/.250735/.249819,
  4.5/.248903/.245899/.242018,
  5/.238137/.233368/.228352,
  5.5/.223337/.218058/.212818,
  6/.207578/.202368/.197326}


\chicurve{ord13}{.199942}{%
  3.5/.214198/.223778/.229382,
  4/.234985/.236754/.236337,
  4.5/.235920/.233360/.229884,
  5/.226408/.222003/.217322,
  5.5/.212640/.207666/.202707,
  6/.197747/.192795/.187993}


\chicurve{ord14}{.213702}{%
  3.5/.227269/.236246/.241335,
  4/.246424/.247768/.246984,
  4.5/.246199/.243324/.239547,
  5/.235771/.231082/.226124,
  5.5/.221166/.215926/.210721,
  6/.205516/.200338/.195336}


\chicurve{ord14}{.203563}{%
  3.5/.217613/.227005/.232464,
  4/.237923/.239591/.239098,
  4.5/.238606/.235990/.232450,
  5/.228911/.224434/.219672,
  5.5/.214910/.209848/.204807,
  6/.199766/.194739/.189877}


\chicurve{refline}{.2086226}{%
  3.5/.2223823/.2315350/.2368217,
  4/.2421085/.2436633/.2430600,
  4.5/.2424568/.2397284/.2360624,
  5/.2323965/.2277848/.2228994,
  5.5/.2180140/.2128426/.2077137,
  6/.2025849/.1974904/.1925717}


\draw[axis]
  (3.5,.27) -- (3.5,.18) -- (6.5,.18);

\foreach \x in {3.5,4,4.5,5,5.5,6,6.5}{
  \draw[axis] (\x,.18)
    -- ++(0,-.7mm)
    node[below=1pt] {\(\x\)};
}

\foreach \y in {0.18,0.20,0.22,0.24,0.26}{
  \draw[axis] (3.5,\y)
    -- ++(-.7mm,0)
    node[left=1pt] {\(\y\)};
}


\node at (5,.163) {\(\kb T/J\)};

\node[rotate=90] at (2.98,.225)
  {\(J\chi_T\)};


\foreach \n/\col/\tx/\ty/\px/\py in {
  12/hot/4.90/.265/4.5/.254660,
  13/mint/5.53/.256/5/.242018,
  14/cold/6.10/.241/5.5/.226124}{
  \node[text=\col] (n\n) at (\tx,\ty)
    {\(n=\n\)};
  \draw[pointer,\col]
    (n\n.south west) -- (\px,\py);
}

\end{tikzpicture}

\caption{Uniform isothermal susceptibility of the square lattice at \(H=h/(\kb T)=0.30\). The ordinate is \(J\chi_T=J(\partial M/\partial h)_{T,J}=-K\partial_H^2F\), where \(M=-\partial_H F\) is the magnetization per site. Solid curves of the same color give the upper and lower bounds at order \(n\). The dashed curve is the \(n=30\) midpoint. At \(n=14\), the half-width is \(O(10^{-3})\) and the absolute error of the midpoint is below \(8.2\times10^{-5}\).}
\label{fig:bounds}
\end{figure}
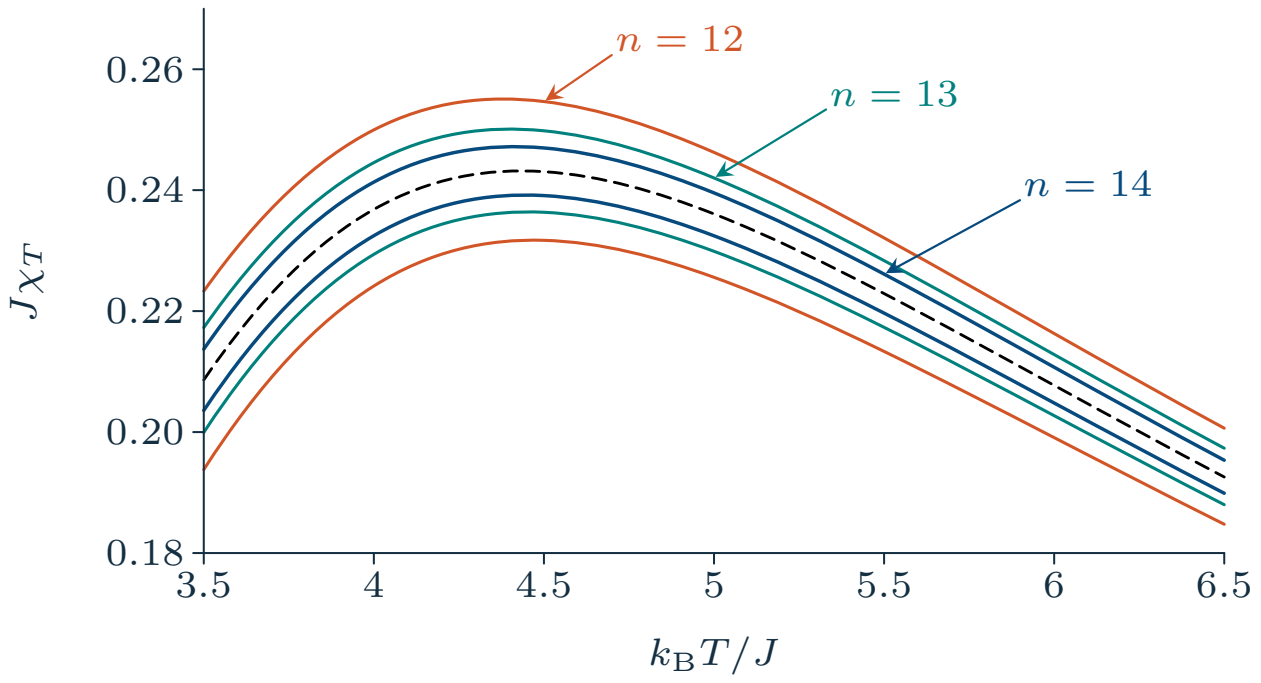

Given these coefficients, evaluating either bound at fixed \(a,b\) takes \(O(qn^2)\) arithmetic operations, independent of \(N\). Figure~%
\ref{fig:bounds} shows the bounds on the isothermal susceptibility of the square lattice at \(H=0.30\). The bounds numerically establish that the susceptibility attains a maximum inside the plotted interval. Supplemental Sec.~%
\ref{sec:coefficients} lists the first fourteen coefficients and the numerical bounds. Higher orders are available in Ref.~%
\cite{mMeissner2023}.

The half-width of the interval in %
\eqref{eq:ends} decreases exponentially with \(n\) at fixed \(H>0\) but diverges as \(H\to0^+\) at fixed \(n\). Replacing \(\lvert c_k(u)\rvert\) by \(1/k\) discards the exchange cost of the excitations. On the square lattice the minimum exchange cost is \(16J\) for both three and four down spins and at least \(20J\) for five or more. Thus every term omitted at fourth order contains a factor \(u^{10}z^5\). Controlling their sum as \(z\to1\) requires a separate estimate. In Supplemental Sec.~%
\ref{sec:uniform} we prove that, uniformly for \(H>0\) as \(u^2z\to0\),
\begin{equation}
\partial_K^a\partial_H^b
(F-F^{(4)})
=O(u^{10}z^5),\quad a+b\leq 3.
\label{eq:weak}
\end{equation}
At low temperatures this estimate controls the linear and second-order responses even for arbitrarily weak positive fields.

\lead{\textbf{Cold and hot states with identical linear responses}}
The mean bond sum per site and the magnetization per site are \(-F_K\) and \(M=-F_H\), respectively, where subscripts denote partial derivatives. Strict convexity of \(-F\) in \(K,H\) (Supplemental Sec.~%
\ref{sec:localization}) makes the map
\[
(K,H)\longmapsto(-F_K,-F_H)
\]
one-to-one. Thus, for a given \(J\), these two averages determine \(T\) and \(h\)~%
\cite{mNguyen2017,mCocco2011}. At fixed \(T\), their linear responses to perturbations \((\Delta J/J,\Delta h/J)\) define a second map,
\begin{equation}
(K,H)\longmapsto
\mathcal X=-K
\begin{pmatrix}
F_{KK}&F_{KH}\\
F_{KH}&F_{HH}
\end{pmatrix}.
\label{eq:X}
\end{equation}
Do these linear responses also uniquely determine the thermodynamic state?

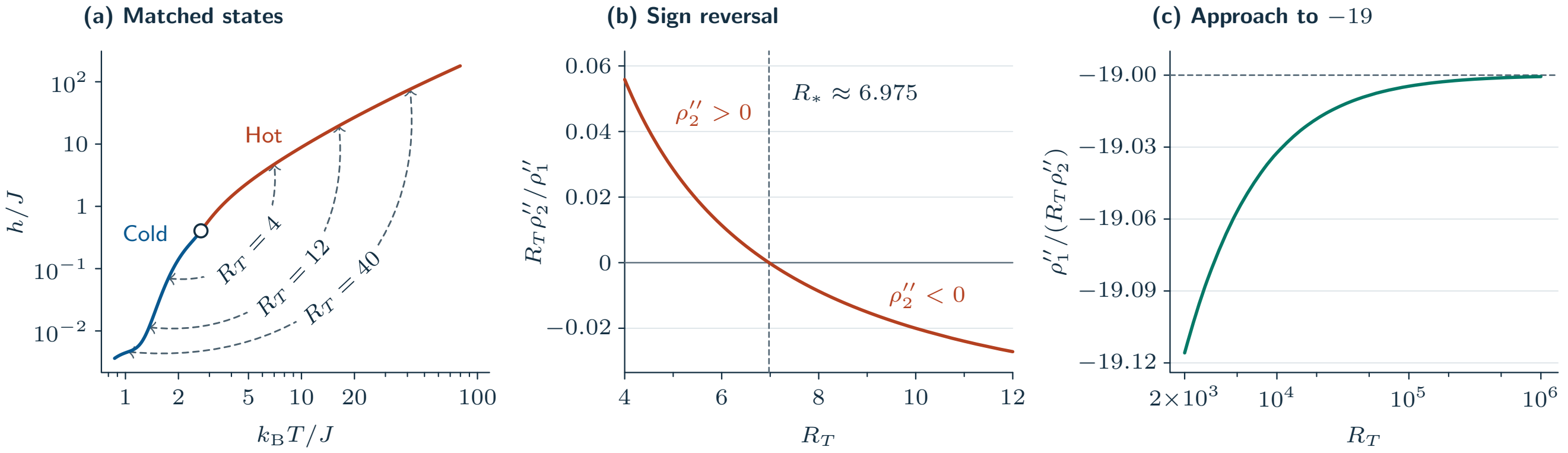
\begin{figure*}[!t]
\centering
\begin{tikzpicture}[diagram,
  panel axis/.style={draw=ink,line width=.43pt},
  light rule/.style={draw=guide!75,line width=.30pt},
  ref rule/.style={draw=ink!72,line width=.50pt,dash pattern=on 1.6pt off 1.2pt},
  response curve/.style={line width=1.04pt}]
\begin{scope}[shift={(0,0)},
  pair link/.style={draw=ink!76,line width=0.54pt,dash pattern=on 1.85pt off 1.5pt}]
\node[anchor=west,subfigure title] at (-2.3,39.55) {(a) Matched states};
\node[rotate=90] at (-9.42,17.9) {\(h/J\)};
\node at (21.625,-7.1) {\(k_{\mathrm B}T/J\)};
\draw[panel axis] (0.00000,4.63250)--++(-.65,0);
\node[anchor=east] at (-1.21000,4.63250) {\(10^{-2}\)};
\draw[panel axis] (0.00000,11.57193)--++(-.65,0);
\node[anchor=east] at (-1.21000,11.57193) {\(10^{-1}\)};
\draw[panel axis] (0.00000,18.51136)--++(-.65,0);
\node[anchor=east] at (-1.21000,18.51136) {\(1\)};
\draw[panel axis] (0.00000,25.45080)--++(-.65,0);
\node[anchor=east] at (-1.21000,25.45080) {\(10\)};
\draw[panel axis] (0.00000,32.39023)--++(-.65,0);
\node[anchor=east] at (-1.21000,32.39023) {\(10^{2}\)};
\draw[panel axis,thin] (0.78006,0.00000)--++(0,-.44);
\draw[panel axis,thin] (1.78346,0.00000)--++(0,-.44);
\draw[panel axis,thin] (12.04010,0.00000)--++(0,-.44);
\draw[panel axis,thin] (14.49087,0.00000)--++(0,-.44);
\draw[panel axis,thin] (17.94503,0.00000)--++(0,-.44);
\draw[panel axis,thin] (19.25824,0.00000)--++(0,-.44);
\draw[panel axis,thin] (20.39579,0.00000)--++(0,-.44);
\draw[panel axis,thin] (21.39919,0.00000)--++(0,-.44);
\draw[panel axis,thin] (31.65584,0.00000)--++(0,-.44);
\draw[panel axis,thin] (34.10660,0.00000)--++(0,-.44);
\draw[panel axis,thin] (36.00756,0.00000)--++(0,-.44);
\draw[panel axis,thin] (37.56076,0.00000)--++(0,-.44);
\draw[panel axis,thin] (38.87397,0.00000)--++(0,-.44);
\draw[panel axis,thin] (40.01152,0.00000)--++(0,-.44);
\draw[panel axis,thin] (41.01492,0.00000)--++(0,-.44);
\draw[panel axis] (2.68102,0.00000)--++(0,-.72);
\node at (2.68102,-2.71000) {\(1\)};
\draw[panel axis] (8.58595,0.00000)--++(0,-.72);
\node at (8.58595,-2.71000) {\(2\)};
\draw[panel axis] (16.39183,0.00000)--++(0,-.72);
\node at (16.39183,-2.71000) {\(5\)};
\draw[panel axis] (22.29675,0.00000)--++(0,-.72);
\node at (22.29675,-2.71000) {\(10\)};
\draw[panel axis] (28.20168,0.00000)--++(0,-.72);
\node at (28.20168,-2.71000) {\(20\)};
\draw[panel axis] (41.91248,0.00000)--++(0,-.72);
\node at (41.91248,-2.71000) {\(100\)};
\draw[panel axis] (0,35.8)--(0,0)--(43.25,0);
\draw[pair link,<->] (7.46039,10.48653)
  .. controls (14.90059,9.72341) and (19.97883,15.19244) .. (19.27024,23.20521)
  node[midway,sloped,fill=white,inner sep=2.2pt] {\(R_T=4\)};
\draw[pair link,<->] (5.31066,5.03860)
  .. controls (18.64709,3.69131) and (27.74973,13.34690) .. (26.47959,27.49346)
  node[midway,sloped,fill=white,inner sep=2.2pt] {\(R_T=12\)};
\draw[pair link,<->] (2.96741,2.30102)
  .. controls (22.76553,0.54611) and (36.27853,13.12299) .. (34.39299,31.54959)
  node[midway,sloped,fill=white,inner sep=2.2pt] {\(R_T=40\)};
\draw[response curve,cold] (1.47009,1.57827)
  .. controls (1.50864,1.60514) and (1.54719,1.63130) .. (1.58573,1.65660)
  .. controls (1.62745,1.68398) and (1.66917,1.71055) .. (1.71089,1.73622)
  .. controls (1.74845,1.75933) and (1.78601,1.78175) .. (1.82357,1.80344)
  .. controls (1.86407,1.82681) and (1.90456,1.84950) .. (1.94506,1.87133)
  .. controls (1.98894,1.89499) and (2.03283,1.91786) .. (2.07672,1.93980)
  .. controls (2.12456,1.96371) and (2.17241,1.98674) .. (2.22025,2.00878)
  .. controls (2.27278,2.03297) and (2.32530,2.05615) .. (2.37783,2.07836)
  .. controls (2.43596,2.10294) and (2.49409,2.12634) .. (2.55222,2.14900)
  .. controls (2.61718,2.17431) and (2.68214,2.19825) .. (2.74710,2.22207)
  .. controls (2.82053,2.24899) and (2.89397,2.27432) .. (2.96741,2.30102)
  .. controls (3.05165,2.33165) and (3.13588,2.36078) .. (3.22011,2.39431)
  .. controls (3.31850,2.43349) and (3.41689,2.47365) .. (3.51528,2.52243)
  .. controls (3.60756,2.56817) and (3.69984,2.62051) .. (3.79212,2.68183)
  .. controls (3.87177,2.73477) and (3.95141,2.79689) .. (4.03106,2.86796)
  .. controls (4.12235,2.94941) and (4.21364,3.04735) .. (4.30493,3.15618)
  .. controls (4.37399,3.23851) and (4.44305,3.33445) .. (4.51212,3.43719)
  .. controls (4.58945,3.55225) and (4.66679,3.68348) .. (4.74413,3.82096)
  .. controls (4.78653,3.89633) and (4.82893,3.97828) .. (4.87133,4.06190)
  .. controls (4.91664,4.15127) and (4.96196,4.24505) .. (5.00728,4.34181)
  .. controls (5.05592,4.44568) and (5.10457,4.55427) .. (5.15322,4.66569)
  .. controls (5.20570,4.78590) and (5.25818,4.91101) .. (5.31066,5.03860)
  .. controls (5.36762,5.17706) and (5.42458,5.32041) .. (5.48154,5.46558)
  .. controls (5.54379,5.62426) and (5.60604,5.78785) .. (5.66830,5.95164)
  .. controls (5.68147,5.98631) and (5.69465,6.02139) .. (5.70783,6.05638)
  .. controls (5.72127,6.09208) and (5.73471,6.12787) .. (5.74815,6.16373)
  .. controls (5.76186,6.20032) and (5.77558,6.23699) .. (5.78930,6.27372)
  .. controls (5.80330,6.31121) and (5.81730,6.34879) .. (5.83130,6.38640)
  .. controls (5.84561,6.42482) and (5.85991,6.46330) .. (5.87421,6.50181)
  .. controls (5.88883,6.54117) and (5.90345,6.58058) .. (5.91806,6.62000)
  .. controls (5.93301,6.66031) and (5.94795,6.70066) .. (5.96289,6.74102)
  .. controls (5.97818,6.78230) and (5.99347,6.82361) .. (6.00875,6.86490)
  .. controls (6.02440,6.90717) and (6.04005,6.94946) .. (6.05570,6.99171)
  .. controls (6.07172,7.03499) and (6.08775,7.07827) .. (6.10377,7.12150)
  .. controls (6.12019,7.16581) and (6.13662,7.21010) .. (6.15304,7.25432)
  .. controls (6.16988,7.29967) and (6.18672,7.34500) .. (6.20357,7.39023)
  .. controls (6.22085,7.43666) and (6.23813,7.48304) .. (6.25542,7.52931)
  .. controls (6.27317,7.57683) and (6.29092,7.62428) .. (6.30868,7.67161)
  .. controls (6.32692,7.72025) and (6.34517,7.76878) .. (6.36342,7.81721)
  .. controls (6.37274,7.84194) and (6.38206,7.86663) .. (6.39137,7.89128)
  .. controls (6.40083,7.91629) and (6.41028,7.94128) .. (6.41974,7.96621)
  .. controls (6.43907,8.01717) and (6.45840,8.06804) .. (6.47774,8.11868)
  .. controls (6.49767,8.17088) and (6.51760,8.22292) .. (6.53753,8.27473)
  .. controls (6.55809,8.32820) and (6.57866,8.38147) .. (6.59923,8.43448)
  .. controls (6.62048,8.48925) and (6.64173,8.54380) .. (6.66299,8.59804)
  .. controls (6.68497,8.65417) and (6.70696,8.71004) .. (6.72895,8.76557)
  .. controls (6.75173,8.82311) and (6.77451,8.88035) .. (6.79729,8.93721)
  .. controls (6.82093,8.99622) and (6.84457,9.05490) .. (6.86821,9.11315)
  .. controls (6.89278,9.17371) and (6.91735,9.23389) .. (6.94193,9.29359)
  .. controls (6.96752,9.35578) and (6.99311,9.41754) .. (7.01870,9.47877)
  .. controls (7.04540,9.54267) and (7.07211,9.60610) .. (7.09881,9.66894)
  .. controls (7.12675,9.73468) and (7.15468,9.79988) .. (7.18261,9.86443)
  .. controls (7.21190,9.93211) and (7.24120,9.99920) .. (7.27049,10.06557)
  .. controls (7.30129,10.13535) and (7.33210,10.20447) .. (7.36290,10.27278)
  .. controls (7.39540,10.34483) and (7.42789,10.41614) .. (7.46039,10.48653)
  .. controls (7.49479,10.56105) and (7.52920,10.63473) .. (7.56361,10.70738)
  .. controls (7.60018,10.78461) and (7.63676,10.86088) .. (7.67333,10.93599)
  .. controls (7.71239,11.01619) and (7.75145,11.09532) .. (7.79052,11.17311)
  .. controls (7.83245,11.25662) and (7.87439,11.33890) .. (7.91632,11.41965)
  .. controls (7.96162,11.50687) and (8.00691,11.59222) .. (8.05220,11.67670)
  .. controls (8.06412,11.69893) and (8.07604,11.72084) .. (8.08795,11.74275)
  .. controls (8.10013,11.76513) and (8.11230,11.78740) .. (8.12448,11.80956)
  .. controls (8.13692,11.83220) and (8.14937,11.85473) .. (8.16181,11.87714)
  .. controls (8.17454,11.90006) and (8.18727,11.92286) .. (8.19999,11.94554)
  .. controls (8.21302,11.96874) and (8.22604,11.99182) .. (8.23906,12.01476)
  .. controls (8.25240,12.03826) and (8.26573,12.06162) .. (8.27906,12.08485)
  .. controls (8.29272,12.10864) and (8.30638,12.13230) .. (8.32004,12.15582)
  .. controls (8.33404,12.17993) and (8.34804,12.20389) .. (8.36204,12.22771)
  .. controls (8.37641,12.25214) and (8.39077,12.27642) .. (8.40513,12.30055)
  .. controls (8.41987,12.32531) and (8.43460,12.34992) .. (8.44934,12.37437)
  .. controls (8.46448,12.39948) and (8.47962,12.42443) .. (8.49476,12.44921)
  .. controls (8.51032,12.47468) and (8.52587,12.49998) .. (8.54143,12.52511)
  .. controls (8.55743,12.55095) and (8.57344,12.57662) .. (8.58944,12.60210)
  .. controls (8.60591,12.62833) and (8.62238,12.65438) .. (8.63886,12.68023)
  .. controls (8.65583,12.70686) and (8.67280,12.73331) .. (8.68977,12.75954)
  .. controls (8.70726,12.78660) and (8.72476,12.81345) .. (8.74226,12.84009)
  .. controls (8.76032,12.86758) and (8.77837,12.89486) .. (8.79643,12.92192)
  .. controls (8.81508,12.94987) and (8.83374,12.97760) .. (8.85239,13.00509)
  .. controls (8.87168,13.03352) and (8.89096,13.06172) .. (8.91025,13.08967)
  .. controls (8.93022,13.11860) and (8.95018,13.14729) .. (8.97015,13.17572)
  .. controls (8.99083,13.20518) and (9.01152,13.23439) .. (9.03221,13.26332)
  .. controls (9.05368,13.29334) and (9.07514,13.32310) .. (9.09661,13.35257)
  .. controls (9.11891,13.38319) and (9.14121,13.41352) .. (9.16350,13.44356)
  .. controls (9.18670,13.47481) and (9.20990,13.50577) .. (9.23309,13.53642)
  .. controls (9.25726,13.56835) and (9.28142,13.59997) .. (9.30559,13.63129)
  .. controls (9.33081,13.66396) and (9.35602,13.69631) .. (9.38124,13.72834)
  .. controls (9.40759,13.76182) and (9.43395,13.79497) .. (9.46031,13.82780)
  .. controls (9.48792,13.86218) and (9.51552,13.89622) .. (9.54313,13.92994)
  .. controls (9.57210,13.96534) and (9.60108,14.00038) .. (9.63006,14.03514)
  .. controls (9.66055,14.07170) and (9.69104,14.10791) .. (9.72153,14.14386)
  .. controls (9.75370,14.18179) and (9.78588,14.21937) .. (9.81805,14.25675)
  .. controls (9.85212,14.29633) and (9.88619,14.33556) .. (9.92026,14.37470)
  .. controls (9.95648,14.41630) and (9.99270,14.45759) .. (10.02892,14.49892)
  .. controls (10.06761,14.54307) and (10.10630,14.58698) .. (10.14499,14.63111)
  .. controls (10.18656,14.67854) and (10.22813,14.72584) .. (10.26970,14.77362)
  .. controls (10.31468,14.82532) and (10.35966,14.87711) .. (10.40464,14.92966)
  .. controls (10.45371,14.98698) and (10.50278,15.04472) .. (10.55185,15.10347)
  .. controls (10.60585,15.16813) and (10.65986,15.23366) .. (10.71387,15.30032)
  .. controls (10.77384,15.37434) and (10.83381,15.44985) .. (10.89378,15.52608)
  .. controls (10.93310,15.57606) and (10.97241,15.62688) .. (11.01173,15.67773)
  .. controls (11.02544,15.69547) and (11.03916,15.71333) .. (11.05287,15.73119)
  .. controls (11.06549,15.74762) and (11.07811,15.76409) .. (11.09072,15.78059);
\draw[response curve,hot] (11.09924,15.79172)
  .. controls (11.11204,15.80847) and (11.12484,15.82525) .. (11.13764,15.84205)
  .. controls (11.15190,15.86078) and (11.16616,15.87952) .. (11.18042,15.89831)
  .. controls (11.22343,15.95496) and (11.26643,16.01187) .. (11.30943,16.06873)
  .. controls (11.38156,16.16409) and (11.45369,16.26010) .. (11.52582,16.35513)
  .. controls (11.59804,16.45027) and (11.67026,16.54546) .. (11.74248,16.63926)
  .. controls (11.81427,16.73250) and (11.88605,16.82515) .. (11.95784,16.91631)
  .. controls (12.02878,17.00640) and (12.09972,17.09551) .. (12.17066,17.18316)
  .. controls (12.24046,17.26941) and (12.31027,17.35449) .. (12.38007,17.43819)
  .. controls (12.44855,17.52031) and (12.51703,17.60121) .. (12.58551,17.68083)
  .. controls (12.65256,17.75880) and (12.71961,17.83558) .. (12.78667,17.91120)
  .. controls (12.85225,17.98517) and (12.91783,18.05800) .. (12.98340,18.12981)
  .. controls (13.04750,18.19998) and (13.11159,18.26912) .. (13.17568,18.33733)
  .. controls (13.23831,18.40397) and (13.30093,18.46967) .. (13.36355,18.53454)
  .. controls (13.42473,18.59792) and (13.48591,18.66044) .. (13.54709,18.72222)
  .. controls (13.60687,18.78258) and (13.66664,18.84217) .. (13.72642,18.90110)
  .. controls (13.78483,18.95868) and (13.84325,19.01557) .. (13.90166,19.07188)
  .. controls (13.95876,19.12691) and (14.01586,19.18131) .. (14.07296,19.23519)
  .. controls (14.12879,19.28787) and (14.18462,19.33998) .. (14.24045,19.39162)
  .. controls (14.29506,19.44213) and (14.34967,19.49213) .. (14.40427,19.54169)
  .. controls (14.45770,19.59019) and (14.51113,19.63823) .. (14.56456,19.68588)
  .. controls (14.61686,19.73252) and (14.66916,19.77875) .. (14.72145,19.82462)
  .. controls (14.77266,19.86953) and (14.82386,19.91407) .. (14.87507,19.95829)
  .. controls (14.92522,20.00160) and (14.97538,20.04456) .. (15.02553,20.08724)
  .. controls (15.07467,20.12905) and (15.12381,20.17055) .. (15.17296,20.21179)
  .. controls (15.22112,20.25220) and (15.26929,20.29233) .. (15.31745,20.33222)
  .. controls (15.36468,20.37133) and (15.41190,20.41018) .. (15.45913,20.44880)
  .. controls (15.50545,20.48668) and (15.55177,20.52433) .. (15.59808,20.56176)
  .. controls (15.64353,20.59849) and (15.68897,20.63500) .. (15.73441,20.67133)
  .. controls (15.77901,20.70697) and (15.82361,20.74241) .. (15.86821,20.77768)
  .. controls (15.91199,20.81231) and (15.95577,20.84674) .. (15.99955,20.88102)
  .. controls (16.04255,20.91467) and (16.08554,20.94816) .. (16.12853,20.98149)
  .. controls (16.17077,21.01424) and (16.21300,21.04682) .. (16.25523,21.07927)
  .. controls (16.29672,21.11115) and (16.33822,21.14288) .. (16.37971,21.17448)
  .. controls (16.42049,21.20554) and (16.46127,21.23646) .. (16.50205,21.26726)
  .. controls (16.54214,21.29753) and (16.58223,21.32768) .. (16.62232,21.35772)
  .. controls (16.66174,21.38726) and (16.70116,21.41667) .. (16.74058,21.44598)
  .. controls (16.77935,21.47481) and (16.81812,21.50353) .. (16.85689,21.53215)
  .. controls (16.89504,21.56031) and (16.93318,21.58836) .. (16.97132,21.61632)
  .. controls (17.00886,21.64383) and (17.04639,21.67124) .. (17.08392,21.69857)
  .. controls (17.12087,21.72547) and (17.15781,21.75227) .. (17.19475,21.77900)
  .. controls (17.23112,21.80531) and (17.26749,21.83153) .. (17.30385,21.85768)
  .. controls (17.33966,21.88342) and (17.37547,21.90915) .. (17.41128,21.93468)
  .. controls (17.54926,22.03302) and (17.68723,22.13073) .. (17.82521,22.22726)
  .. controls (17.95543,22.31836) and (18.08564,22.40846) .. (18.21586,22.49786)
  .. controls (18.33911,22.58247) and (18.46236,22.66628) .. (18.58561,22.74950)
  .. controls (18.70257,22.82848) and (18.81953,22.90680) .. (18.93649,22.98462)
  .. controls (19.04774,23.05865) and (19.15899,23.13214) .. (19.27024,23.20521)
  .. controls (19.37629,23.27486) and (19.48234,23.34406) .. (19.58839,23.41290)
  .. controls (19.68969,23.47865) and (19.79098,23.54402) .. (19.89228,23.60908)
  .. controls (19.98922,23.67134) and (20.08616,23.73327) .. (20.18309,23.79493)
  .. controls (20.27602,23.85404) and (20.36894,23.91286) .. (20.46186,23.97144)
  .. controls (20.55107,24.02769) and (20.64029,24.08369) .. (20.72951,24.13948)
  .. controls (20.81529,24.19312) and (20.90107,24.24655) .. (20.98686,24.29979)
  .. controls (21.06945,24.35105) and (21.15205,24.40212) .. (21.23465,24.45302)
  .. controls (21.31428,24.50210) and (21.39391,24.55101) .. (21.47355,24.59976)
  .. controls (21.55041,24.64683) and (21.62728,24.69374) .. (21.70415,24.74051)
  .. controls (21.77843,24.78571) and (21.85271,24.83078) .. (21.92699,24.87572)
  .. controls (21.99885,24.91919) and (22.07071,24.96254) .. (22.14257,25.00578)
  .. controls (22.21216,25.04766) and (22.28175,25.08942) .. (22.35134,25.13107)
  .. controls (22.41879,25.17145) and (22.48624,25.21173) .. (22.55369,25.25191)
  .. controls (22.61913,25.29089) and (22.68457,25.32976) .. (22.75001,25.36858)
  .. controls (22.78201,25.38756) and (22.81401,25.40651) .. (22.84601,25.42544)
  .. controls (22.87755,25.44410) and (22.90909,25.46274) .. (22.94063,25.48135)
  .. controls (23.00238,25.51779) and (23.06413,25.55417) .. (23.12588,25.59047)
  .. controls (23.18593,25.62577) and (23.24598,25.66099) .. (23.30604,25.69615)
  .. controls (23.36448,25.73036) and (23.42292,25.76451) .. (23.48137,25.79859)
  .. controls (23.53829,25.83178) and (23.59521,25.86491) .. (23.65213,25.89798)
  .. controls (23.70760,25.93021) and (23.76307,25.96237) .. (23.81854,25.99448)
  .. controls (23.87264,26.02579) and (23.92673,26.05705) .. (23.98082,26.08825)
  .. controls (24.03360,26.11870) and (24.08639,26.14910) .. (24.13917,26.17944)
  .. controls (24.19070,26.20907) and (24.24223,26.23864) .. (24.29376,26.26817)
  .. controls (24.34410,26.29702) and (24.39444,26.32582) .. (24.44478,26.35458)
  .. controls (24.49398,26.38268) and (24.54318,26.41074) .. (24.59238,26.43876)
  .. controls (24.64049,26.46616) and (24.68860,26.49352) .. (24.73671,26.52083)
  .. controls (24.78378,26.54756) and (24.83084,26.57425) .. (24.87791,26.60089)
  .. controls (24.92398,26.62698) and (24.97005,26.65302) .. (25.01612,26.67903)
  .. controls (25.06123,26.70450) and (25.10634,26.72994) .. (25.15145,26.75534)
  .. controls (25.19564,26.78022) and (25.23984,26.80511) .. (25.28403,26.82989)
  .. controls (25.49242,26.94673) and (25.70082,27.06319) .. (25.90922,27.17881)
  .. controls (26.09934,27.28430) and (26.28947,27.38914) .. (26.47959,27.49346)
  .. controls (26.65441,27.58939) and (26.82922,27.68478) .. (27.00403,27.77976)
  .. controls (27.16582,27.86766) and (27.32762,27.95513) .. (27.48942,28.04224)
  .. controls (27.64002,28.12332) and (27.79062,28.20404) .. (27.94122,28.28445)
  .. controls (28.08208,28.35966) and (28.22295,28.43465) .. (28.36382,28.50921)
  .. controls (28.62095,28.64530) and (28.87808,28.78069) .. (29.13520,28.91511)
  .. controls (29.36533,29.03541) and (29.59546,29.15500) .. (29.82559,29.27378)
  .. controls (30.13117,29.43151) and (30.43676,29.58813) .. (30.74235,29.74362)
  .. controls (31.01085,29.88024) and (31.27935,30.01590) .. (31.54786,30.15068)
  .. controls (31.86193,30.30835) and (32.17601,30.46495) .. (32.49009,30.62040)
  .. controls (32.82944,30.78835) and (33.16879,30.95499) .. (33.50813,31.12059)
  .. controls (33.80309,31.26452) and (34.09804,31.40739) .. (34.39299,31.54959)
  .. controls (34.65402,31.67543) and (34.91504,31.80052) .. (35.17607,31.92509)
  .. controls (35.41030,32.03688) and (35.64453,32.14810) .. (35.87876,32.25893)
  .. controls (36.09128,32.35948) and (36.30380,32.45960) .. (36.51631,32.55941)
  .. controls (36.71087,32.65078) and (36.90543,32.74182) .. (37.09999,32.83259)
  .. controls (37.27944,32.91632) and (37.45889,32.99977) .. (37.63834,33.08302)
  .. controls (37.80489,33.16028) and (37.97145,33.23732) .. (38.13800,33.31419)
  .. controls (38.29343,33.38591) and (38.44885,33.45745) .. (38.60427,33.52885)
  .. controls (38.74998,33.59578) and (38.89568,33.66256) .. (39.04139,33.72920)
  .. controls (39.20504,33.80405) and (39.36869,33.87872) .. (39.53234,33.95323)
  .. controls (39.68530,34.02288) and (39.83826,34.09238) .. (39.99123,34.16173);
\node[text=cold] at (4.9,15.55) {Cold};
\node[text=hot] at (18.1,26.5) {Hot};
\draw[draw=ink,fill=white,line width=.67pt] (11.09498,15.78615) circle[radius=.73mm];
\end{scope}
\begin{scope}[shift={(58.32,0)}]
\node[anchor=west,subfigure title] at (-2.3,39.55) {(b) Sign reversal};
\node[rotate=90] at (-10.0,17.9) {\(R_T\rho_2^{\prime\prime}/\rho_1^{\prime\prime}\)};
\node at (21.625,-7.1) {\(R_T\)};
\draw[light rule] (0.00000,4.93163)--(43.25000,4.93163);
\draw[panel axis] (0.00000,4.93163)--++(-.65,0);
\node[anchor=east] at (-1.21000,4.93163) {\(-0.02\)};
\draw[panel axis] (0.00000,12.23776)--++(-.65,0);
\node[anchor=east] at (-1.21000,12.23776) {\(0\)};
\draw[light rule] (0.00000,19.54388)--(43.25000,19.54388);
\draw[panel axis] (0.00000,19.54388)--++(-.65,0);
\node[anchor=east] at (-1.21000,19.54388) {\(0.02\)};
\draw[light rule] (0.00000,26.85000)--(43.25000,26.85000);
\draw[panel axis] (0.00000,26.85000)--++(-.65,0);
\node[anchor=east] at (-1.21000,26.85000) {\(0.04\)};
\draw[light rule] (0.00000,34.15612)--(43.25000,34.15612);
\draw[panel axis] (0.00000,34.15612)--++(-.65,0);
\node[anchor=east] at (-1.21000,34.15612) {\(0.06\)};
\draw[panel axis,thin] (5.40625,0.00000)--++(0,-.44);
\draw[panel axis,thin] (16.21875,0.00000)--++(0,-.44);
\draw[panel axis,thin] (27.03125,0.00000)--++(0,-.44);
\draw[panel axis,thin] (37.84375,0.00000)--++(0,-.44);
\draw[panel axis] (0.00000,0.00000)--++(0,-.72);
\node at (0.00000,-2.71000) {\(4\)};
\draw[panel axis] (10.81250,0.00000)--++(0,-.72);
\node at (10.81250,-2.71000) {\(6\)};
\draw[panel axis] (21.62500,0.00000)--++(0,-.72);
\node at (21.62500,-2.71000) {\(8\)};
\draw[panel axis] (32.43750,0.00000)--++(0,-.72);
\node at (32.43750,-2.71000) {\(10\)};
\draw[panel axis] (43.25000,0.00000)--++(0,-.72);
\node at (43.25000,-2.71000) {\(12\)};
\draw[panel axis] (0,35.8)--(0,0)--(43.25,0);
\draw[draw=ink!69,line width=.45pt] (0.00000,12.23776)--(43.25000,12.23776);
\draw[ref rule] (16.08391,0.00000)--(16.08391,35.80000);
\draw[response curve,hot] (0.00000,32.64648)
  .. controls (0.36042,31.78315) and (0.72083,30.96154) .. (1.08125,30.18922)
  .. controls (1.44167,29.41690) and (1.80208,28.68858) .. (2.16250,27.99741)
  .. controls (2.52292,27.30624) and (2.88333,26.65231) .. (3.24375,26.03011)
  .. controls (3.60417,25.40790) and (3.96458,24.81749) .. (4.32500,24.25437)
  .. controls (4.68542,23.69126) and (5.04583,23.15549) .. (5.40625,22.64340)
  .. controls (5.76667,22.13131) and (6.12708,21.64293) .. (6.48750,21.17520)
  .. controls (6.84792,20.70748) and (7.20833,20.26044) .. (7.56875,19.83154)
  .. controls (7.92917,19.40265) and (8.28958,18.99191) .. (8.65000,18.59720)
  .. controls (9.01042,18.20249) and (9.37083,17.82380) .. (9.73125,17.45936)
  .. controls (10.09167,17.09491) and (10.45208,16.74469) .. (10.81250,16.40716)
  .. controls (11.17292,16.06964) and (11.53333,15.74480) .. (11.89375,15.43135)
  .. controls (12.25417,15.11790) and (12.61458,14.81581) .. (12.97500,14.52397)
  .. controls (13.33542,14.23212) and (13.69583,13.95050) .. (14.05625,13.67814)
  .. controls (14.41667,13.40578) and (14.77708,13.14406) .. (15.13750,12.88791)
  .. controls (15.31771,12.75984) and (15.49792,12.63544) .. (15.67813,12.51200)
  .. controls (15.81339,12.41935) and (15.94865,12.32831) .. (16.08391,12.23776)
  .. controls (16.12886,12.20766) and (16.17380,12.17758) .. (16.21875,12.14808)
  .. controls (16.57917,11.91156) and (16.93958,11.67824) .. (17.30000,11.45409)
  .. controls (17.66042,11.22994) and (18.02083,11.01274) .. (18.38125,10.80191)
  .. controls (18.74167,10.59109) and (19.10208,10.38661) .. (19.46250,10.18800)
  .. controls (19.82292,9.98939) and (20.18333,9.79659) .. (20.54375,9.60919)
  .. controls (20.90417,9.42180) and (21.26458,9.23975) .. (21.62500,9.06268)
  .. controls (21.98542,8.88562) and (22.34583,8.71348) .. (22.70625,8.54595)
  .. controls (23.06667,8.37842) and (23.42708,8.21545) .. (23.78750,8.05674)
  .. controls (24.14792,7.89803) and (24.50833,7.74354) .. (24.86875,7.59300)
  .. controls (25.22917,7.44247) and (25.58958,7.29586) .. (25.95000,7.15292)
  .. controls (26.31042,7.00998) and (26.67083,6.87069) .. (27.03125,6.73481)
  .. controls (27.39167,6.59894) and (27.75208,6.46646) .. (28.11250,6.33718)
  .. controls (28.47292,6.20789) and (28.83333,6.08177) .. (29.19375,5.95864)
  .. controls (29.55417,5.83550) and (29.91458,5.71532) .. (30.27500,5.59793)
  .. controls (30.63542,5.48054) and (30.99583,5.36592) .. (31.35625,5.25391)
  .. controls (31.71667,5.14190) and (32.07708,5.02929) .. (32.43750,4.92552)
  .. controls (34.23958,4.40671) and (36.04167,3.91599) .. (37.84375,3.48678)
  .. controls (39.64583,3.05757) and (41.44792,2.66436) .. (43.25000,2.32153);
\node[anchor=west] at (18.3,31.1) {\(R_*\approx 6.975\)};
\node[text=hot] at (9.90,28.9) {\(\rho_2''>0\)};
\node[text=hot] at (33.7,8.60) {\(\rho_2''<0\)};
\end{scope}
\begin{scope}[shift={(119.1,0)}]
\node[anchor=west,subfigure title] at (-2.3,39.55) {(c) Approach to \(-19\)};
\node[rotate=90] at (-12.74,17.9) {\(\rho_1^{\prime\prime}/(R_T\rho_2^{\prime\prime})\)};
\node at (21.625,-7.1) {\(R_T\)};
\draw[light rule] (0.00000,1.06866)--(43.25000,1.06866);
\draw[panel axis] (0.00000,1.06866)--++(-.65,0);
\node[anchor=east] at (-1.21000,1.06866) {\(-19.12\)};
\draw[light rule] (0.00000,9.08358)--(43.25000,9.08358);
\draw[panel axis] (0.00000,9.08358)--++(-.65,0);
\node[anchor=east] at (-1.21000,9.08358) {\(-19.09\)};
\draw[light rule] (0.00000,17.09851)--(43.25000,17.09851);
\draw[panel axis] (0.00000,17.09851)--++(-.65,0);
\node[anchor=east] at (-1.21000,17.09851) {\(-19.06\)};
\draw[light rule] (0.00000,25.11343)--(43.25000,25.11343);
\draw[panel axis] (0.00000,25.11343)--++(-.65,0);
\node[anchor=east] at (-1.21000,25.11343) {\(-19.03\)};
\draw[panel axis] (0.00000,33.12836)--++(-.65,0);
\node[anchor=east] at (-1.21000,33.12836) {\(-19.00\)};
\draw[panel axis,thin] (7.48251,0.00000)--++(0,-.44);
\draw[panel axis,thin] (16.33934,0.00000)--++(0,-.44);
\draw[panel axis,thin] (22.19339,0.00000)--++(0,-.44);
\draw[panel axis,thin] (31.05022,0.00000)--++(0,-.44);
\draw[panel axis,thin] (36.90426,0.00000)--++(0,-.44);
\draw[panel axis] (1.62847,0.00000)--++(0,-.72);
\node at (1.62847,-2.71000) {\(2{\times}10^3\)};
\draw[panel axis] (11.91093,0.00000)--++(0,-.72);
\node at (11.91093,-2.71000) {\(10^4\)};
\draw[panel axis] (26.62180,0.00000)--++(0,-.72);
\node at (26.62180,-2.71000) {\(10^5\)};
\draw[panel axis] (41.33268,0.00000)--++(0,-.72);
\node at (41.33268,-2.71000) {\(10^6\)};
\draw[panel axis] (0,35.8)--(0,0)--(43.25,0);
\draw[ref rule] (0.00000,33.12836)--(43.25000,33.12836);
\draw[response curve,mint] (1.62847,2.18499)
  .. controls (2.49195,5.28880) and (3.35544,8.14268) .. (4.21893,10.46592)
  .. controls (5.30679,13.39285) and (6.39465,15.92566) .. (7.48251,17.96471)
  .. controls (8.48344,19.84081) and (9.48437,21.38235) .. (10.48530,22.73767)
  .. controls (10.96051,23.38113) and (11.43572,23.95879) .. (11.91093,24.46634)
  .. controls (12.91186,25.53539) and (13.91278,26.49310) .. (14.91371,27.25205)
  .. controls (15.86413,27.97269) and (16.81455,28.58574) .. (17.76497,29.08490)
  .. controls (18.76590,29.61060) and (19.76683,30.05558) .. (20.76776,30.41447)
  .. controls (21.73515,30.76134) and (22.70254,31.05377) .. (23.66993,31.29037)
  .. controls (24.65389,31.53101) and (25.63784,31.73401) .. (26.62180,31.89667)
  .. controls (27.62273,32.06213) and (28.62366,32.20043) .. (29.62459,32.31160)
  .. controls (30.57501,32.41716) and (31.52543,32.50581) .. (32.47585,32.57707)
  .. controls (33.47678,32.65212) and (34.47770,32.71493) .. (35.47863,32.76499)
  .. controls (36.44602,32.81338) and (37.41341,32.85376) .. (38.38080,32.88610)
  .. controls (39.36476,32.91900) and (40.34872,32.94781) .. (41.33268,32.96834);
\end{scope}
\end{tikzpicture}
\caption{Matched states on the infinite square lattice. (a) Dashed arrows pair cold (blue) and hot (red) states with \(\mathcal X_1=\mathcal X_2\) at the indicated \(R_T=T_2/T_1\). The open circle marks their estimated common limit as \(R_T\to1^+\), \((k_{\mathrm B}T/J,h/J)\approx(2.68497,0.40484)\). This temperature is approximately \(1.183T_c\), where \(T_c\) is the zero-field critical temperature~%
\cite{mOnsager1944,mBeffara2012}. (b) Along the common stationary direction on the sampled branch, the hot-state second-order response \(\rho_2''\) changes sign at \(R_*\approx6.975\) (vertical dashed line), while \(\rho_1''\) remains positive. (c) The scaled cold-to-hot response ratio approaches \(-19\) (horizontal dashed line).}
\label{fig:pair}
\end{figure*}

Fix \(J\) and vary the two positive fields independently. Denote the response matrices of the cold state \((T_1,h_1)\) and the hot state \((T_2,h_2)\) by \(\mathcal X_1\) and \(\mathcal X_2\), and prescribe \(R_T=T_2/T_1=K_1/K_2>1\). \emph{On the infinite square lattice, every sufficiently large finite \(R_T\) admits a unique pair with \(\mathcal X_1=\mathcal X_2\ne0\). No third state shares this matrix.} Figure~%
\ref{fig:pair}(a) shows the two branches in the temperature--field plane.

To relate these responses to local excitations, we introduce the density \(\rho\) of nearest-neighbor down-spin pairs. For an observable \(A\), we write \(\langle A\rangle=Z_N^{-1}\sum_{\{\sigma_i\}}A\,\ee^{-\beta E}\), where \(E\) is the configuration energy. Since \((1-\sigma_i)/2\) is one for a down spin and zero otherwise, the mean number of such pairs per site is
\begin{equation}
\begin{aligned}
\rho_N
&=\frac{1}{4N}\sum_{\langle i,j\rangle}
\langle(1-\sigma_i)(1-\sigma_j)\rangle,\\
\rho
&=\lim_{N\to\infty}\rho_N=\frac14\left(q/2-F_K+qF_H\right).
\end{aligned}
\label{eq:rho}
\end{equation}
Differentiation gives
\begin{equation}
\begin{aligned}
4\rho_H&=qF_{HH}-F_{KH},\\
4\rho_K&=qF_{KH}-F_{KK}.
\end{aligned}
\label{eq:slopes}
\end{equation}
Thus matching \(\mathcal X\) is equivalent to matching the field response of the magnetization \(-KF_{HH}\) and both responses of the pair density, \(K\rho_H\) and \(K\rho_K\).

We first match the leading terms at a prescribed \(R_T>1\) and check this approximation below. On the square lattice (\(q=4\)), the first four coefficients in %
\eqref{sm:coeff} of the Supplemental Material and the estimate~%
\eqref{eq:weak} give, as \(u^2z\to0\),
\begin{equation}
\begin{aligned}
F_{HH}&=-4u^4z+O(u^6z^2),\\
\rho&=2u^6z^2+(12-16u^2)u^8z^3\\
&\quad+4u^8z^4+O(u^{10}z^4).
\end{aligned}
\label{eq:four}
\end{equation}
Single flips and adjacent pairs give the leading terms \(4Ku^4z\) and \(-8Ku^6z^2\) in \(-KF_{HH}\) and \(K\rho_H\), respectively. Matching these terms gives
\begin{equation}
\begin{aligned}
u_1^2z_1&=u_2^2z_2,\\
K_1u_1^2&=K_2u_2^2.
\end{aligned}
\label{eq:matching}
\end{equation}
At this order \(R_T\) fixes both temperatures and \(z_2=z_1/R_T\), leaving \(h_1\) undetermined.

The leading term in \(\rho\) gives \(\rho_K=3\rho_H\), so matching \(K\rho_K\) adds no constraint at this order. Consider the perturbation at fixed \(T_\alpha\), \(\alpha=1,2\),
\begin{equation}
J\to(1+\delta)J,\qquad
h_\alpha\to h_\alpha-\lambda\delta J,
\label{eq:path}
\end{equation}
where \(J\) is the unperturbed exchange and \(\delta,\lambda\) are dimensionless. Primes denote derivatives with respect to \(\delta\) at \(\delta=0\) with \(\lambda\) fixed. Since \(\rho'=K(\rho_K-\lambda\rho_H)\), two states with the same nonzero \(K\rho_H\) have equal \(K\rho_K\) precisely when \(\rho\) has a common stationary direction. By %
\eqref{eq:slopes}, its slope is
\begin{equation}
\lambda_*=\frac{\rho_K}{\rho_H}
=\frac{qF_{KH}-F_{KK}}{qF_{HH}-F_{KH}},
\label{eq:dir}
\end{equation}
where \(\rho_H=-8u^6z^2[1+O(u^2z)]<0\) for sufficiently small \(u^2z\).

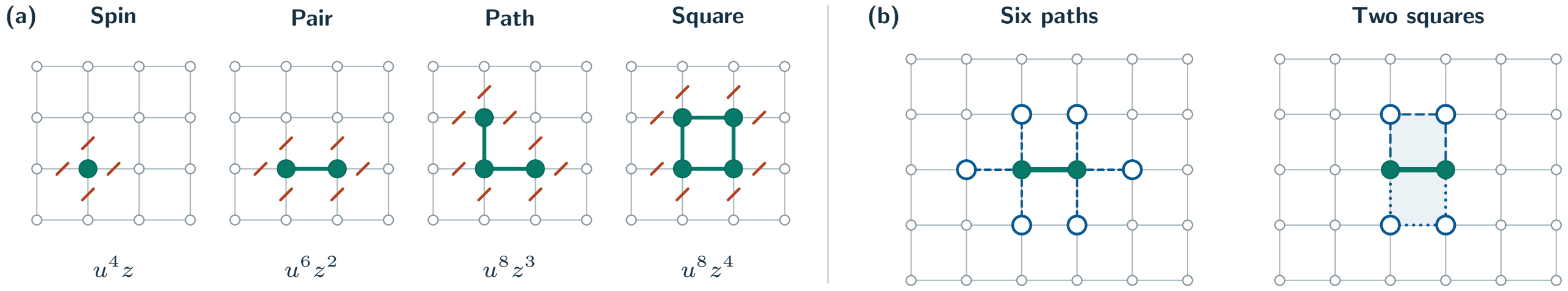
\begin{figure*}[!t]
\centering
\begin{tikzpicture}[diagram,baseline=0pt]
\node[subfigure title,anchor=west] at (0,28.5) {(a)};
\foreach \shiftx/\idx/\heading/\weight in
 {12/1/Spin/{u^4z},33.5/2/Pair/{u^6z^2},
  55/3/Path/{u^8z^3},76.5/4/Square/{u^8z^4}}{
  \begin{scope}[shift={(\shiftx,0)}]
    \node[subfigure title] at (0,28.5) {\heading};
    \node at (0,1.5) {\(\weight\)};
    \begin{scope}[x=5.55mm,y=5.55mm,shift={(-1.5,1.18)}]
    \spinGrid{3}{3}
    \ifcase\idx\relax
    \or
      \downSites{1/1}
      \markCuts{.5/1,1.5/1,1/.5,1/1.5}
    \or
      \draw[inside edge] (1,1)--(2,1);
      \downSites{1/1,2/1}
      \markCuts{.5/1,2.5/1,1/.5,2/.5,1/1.5,2/1.5}
    \or
      \draw[inside edge] (1,2)--(1,1)--(2,1);
      \downSites{1/1,2/1,1/2}
      \markCuts{.5/1,2.5/1,1/.5,2/.5,2/1.5,.5/2,1.5/2,1/2.5}
    \or
      \draw[inside edge] (1,1) rectangle (2,2);
      \downSites{1/1,2/1,1/2,2/2}
      \markCuts{.5/1,2.5/1,1/.5,2/.5,.5/2,2.5/2,1/2.5,2/2.5}
    \fi
    \end{scope}
  \end{scope}
}
\end{tikzpicture}%
\hspace{4mm}%
\begin{tikzpicture}[diagram,baseline=0pt]
\draw[gridline,line width=.6pt] (-4,-.25)--(-4,29.75);
\node[subfigure title,anchor=west] at (0,28.5) {(b)};
\foreach \shiftx/\idx/\heading in {5/1/{Six paths},45/2/{Two squares}}{
  \begin{scope}[shift={(\shiftx,0)}]
    \node[subfigure title] at (15,28.5) {\heading};
    \begin{scope}[x=6mm,y=6mm]
    \spinGrid{5}{4}
    \ifnum\idx=1
      \foreach \px/\py/\base in {1/2/2,2/3/2,2/1/2,3/3/3,3/1/3,4/2/3}{
        \draw[candidate edge] (\base,2)--(\px,\py);
        \filldraw[candidate site] (\px,\py) circle[radius=.98mm];
      }
    \else
      \fill[cold!8] (2,2) rectangle (3,3);
      \fill[cold!8] (2,2) rectangle (3,1);
      \draw[candidate edge,dash pattern=on 2.5pt off 1.65pt] (2,2)--(2,3)--(3,3)--(3,2);
      \draw[draw=cold,dash pattern=on 0pt off 2.1pt,line width=.93pt] (2,2)--(2,1)--(3,1)--(3,2);
      \foreach \px in {2,3}\foreach \py in {1,3}
        \filldraw[candidate site] (\px,\py) circle[radius=.98mm];
    \fi
    \draw[inside edge,line width=1.6pt] (2,2)--(3,2);
    \downSites{2/2,3/2}
    \end{scope}
  \end{scope}
}
\end{tikzpicture}
\caption{(a) Down spins (filled circles), broken bonds (slashes), and Boltzmann weights. (b) Flipping one marked neighbor of the fixed pair forms a path. Flipping both upper or both lower neighbors completes a square.}
\label{fig:excitations}
\end{figure*}

At \(\lambda=3\) the excitation energy \(12J+4h_\alpha\) of an isolated pair is unchanged. The remaining terms in %
\eqref{eq:four} shift the stationary slope according to
\begin{equation}
\frac{3-\lambda_*}{u^2z}
=
\underbrace{3}_{\text{paths}}
+\underbrace{4u^2}_{\text{normalization}}
+\underbrace{4z}_{\text{squares}}
+O(u^2z).
\label{eq:slopeweights}
\end{equation}
We explain these contributions below using Fig.~%
\ref{fig:excitations}(b). Since \(u^2z\) agrees to leading order, the path terms cancel when we match the first corrections to \(\lambda_*\). This leaves \(u_1^2+z_1=u_2^2+z_2\). The pairs \((u_1^2,z_1)\) and \((u_2^2,z_2)\) therefore have equal sums and products. Since \(K_1\ne K_2\), the leading equations give
\[
z_1=u_2^2,\qquad z_2=u_1^2.
\]

Solving %
\eqref{eq:matching} with \(K_1=R_TK_2\) gives \(4(K_1-K_2)=\ln R_T\). At this candidate pair
\[
u_1^2z_1=u_2^2z_2
=R_T^{-(R_T+1)/(R_T-1)}.
\]
Both expansion parameters thus vanish as \(R_T\to\infty\). With the remainders and their derivatives controlled by %
\eqref{eq:weak}, the exact matching equations reduce to a contraction near the candidate for every sufficiently large \(R_T\). We also exclude all other pairs at the prescribed ratio and any third state with the same matrix (Supplemental Secs.~%
\ref{sec:localization} and %
\ref{sec:matchproof}). For the exact pair, %
\eqref{eq:matching} holds up to relative errors \(O(R_T^{-1})\), and
\begin{equation}
\begin{aligned}
4K_1
&=\frac{R_T\ln R_T}{R_T-1}
+O(R_T^{-1}),\\
z_1
&=R_T^{-1/(R_T-1)}
+O(R_T^{-1}),\\
z_2
&=R_T^{-R_T/(R_T-1)}
+O(R_T^{-2}).
\end{aligned}
\label{eq:scales}
\end{equation}
In terms of the temperatures and fields,
\begin{equation}
\begin{aligned}
\frac{k_{\mathrm B}T_1}{J}
&=\frac{4(R_T-1)}{R_T\ln R_T}
+O\left(\frac1{R_T\ln^2R_T}\right),\\
\frac{k_{\mathrm B}T_2}{J}
&=\frac{4(R_T-1)}{\ln R_T}
+O\left(\frac1{\ln^2R_T}\right),\\
\frac{h_1}{J}
&=\frac2{R_T}
+O\left(\frac1{R_T\ln R_T}\right),\\
\frac{h_2}{J}
&=2R_T
+O\left(\frac1{\ln R_T}\right).
\end{aligned}
\label{eq:fieldscales}
\end{equation}
Spin flips are thus suppressed predominantly by exchange in the cold state and by the field in the hot state.

For a matched pair, \(\rho_1'=\rho_2'\) for every \(\lambda\). At \(\lambda_*\) both derivatives vanish. For sufficiently large \(R_T\) we find \(\rho_1''>0>\rho_2''\). A small perturbation of either sign along this direction therefore increases the pair density in the cold state and decreases it in the hot state. Numerically, \(\rho_1''\) stays positive along the sampled branch, while \(\rho_2''\) changes from positive to negative at \(R_T=R_*\approx6.97505912\) [Fig.~%
\ref{fig:pair}(b)]. The scaled ratio \(\rho_1''/(R_T\rho_2'')\) approaches \(-19\) as \(R_T\) increases [Fig.~%
\ref{fig:pair}(c)].

\begin{table*}[!t]
\caption{Lattice dependence of temperature ambiguity.
Matched states have identical uniform linear response matrices
at fixed \(J\) and independently adjustable positive fields.
The \(R_T\) row includes identical states (\(R_T=1\)).
The last row gives the scaled cold-to-hot ratio of quadratic
pair-density responses along the common stationary direction
as \(R_T\to\infty\).
Green highlights a four-site ring on the square and
square-octagon lattices. The derivation is given in Supplemental Sec.~%
\ref{sec:general}.}
\label{tab:lattices}
\centering
\begingroup
\tikzset{net bond/.style={draw=ink!85,line width=.55pt},
  net back/.style={net bond,dash pattern=on 1.45pt off 1.2pt},
  net ring/.style={draw=mint,fill=mint!10,line width=1.1pt}}
\newcommand{\netSite}[2]{\fill[ink] (#1,#2) circle[radius=.405mm];}
\newcommand{\ringSite}[2]{\fill[mint] (#1,#2) circle[radius=.50mm];}
\newcommand{\latticeSketch}[1]{%
\begin{tikzpicture}[diagram,baseline=-.8mm]
  \path[use as bounding box] (-9.3,-6.4) rectangle (9.3,6.4);
  \ifcase#1\relax
  \or 
    \draw[net bond] (-9,0)--(9,0);
    \foreach \cx in {-7.5,-4.5,-1.5,1.5,4.5,7.5} {\netSite{\cx}{0}}
  \or 
    \foreach \cx in {-5.196,0,5.196}{
      \begin{scope}[shift={(\cx,0)}]
        \draw[net bond] (0,3)--(2.598,1.5)--(2.598,-1.5)--(0,-3)
                      --(-2.598,-1.5)--(-2.598,1.5)--cycle;
        \foreach \side in {-1,1}{
          \draw[net bond] (0,3*\side)--(0,5.35*\side);
          \netSite{0}{3*\side}
          \netSite{2.598}{1.5*\side}
          \netSite{-2.598}{1.5*\side}
        }
      \end{scope}
    }
  \or 
    \foreach \cx in {-8.5,-5.1,-1.7,1.7,5.1,8.5}
      \draw[net bond] (\cx,-5.1)--(\cx,5.1);
    \foreach \cy in {-5.1,-1.7,1.7,5.1}
      \draw[net bond] (-8.5,\cy)--(8.5,\cy);
    \foreach \cx in {-8.5,-5.1,-1.7,1.7,5.1,8.5}
      \foreach \cy in {-5.1,-1.7,1.7,5.1} {\netSite{\cx}{\cy}}
    \draw[net ring] (-1.7,-1.7) rectangle (1.7,1.7);
    \foreach \cx in {-1.7,1.7}\foreach \cy in {-1.7,1.7} {\ringSite{\cx}{\cy}}
  \or 
    \draw[net bond] (-8.6,0)--(8.6,0);
    \foreach \side in {-1,1}{
      \draw[net bond] (-6.45,3.724*\side)--(6.45,3.724*\side);
      \foreach \cx in {-6.45,-2.15,2.15,6.45}{
        \draw[net bond] (\cx-2.15,0)--(\cx,3.724*\side)--(\cx+2.15,0);
        \netSite{\cx}{3.724*\side}
      }
    }
    \foreach \cx in {-8.6,-4.3,0,4.3,8.6} {\netSite{\cx}{0}}
  \or 
    \foreach \cx in {-6.76,0,6.76}
      \draw[net bond] (\cx,-1.40)--(\cx,1.40);
    \foreach \cy in {-3.38,3.38}{
      \draw[net bond] (-4.78,\cy)--(-1.98,\cy) (1.98,\cy)--(4.78,\cy);
      \foreach \cx in {-6.76,0,6.76}{
        \begin{scope}[shift={(\cx,\cy)}]
          \draw[net bond] (0,1.98)--(1.98,0)--(0,-1.98)--(-1.98,0)--cycle;
          \foreach \ax/\ay in {0/1.98,1.98/0,0/-1.98,-1.98/0} {\netSite{\ax}{\ay}}
        \end{scope}
      }
    }
    \begin{scope}[shift={(0,3.38)}]
      \draw[net ring] (0,1.98)--(1.98,0)--(0,-1.98)--(-1.98,0)--cycle;
      \foreach \ax/\ay in {0/1.98,1.98/0,0/-1.98,-1.98/0} {\ringSite{\ax}{\ay}}
    \end{scope}
  \or 

    \def\DDunit{0.0194mm}

    \begin{scope}[x=\DDunit,y=-\DDunit,shift={(-438,-332)}]

      \def\DDpalette##1##2##3##4##5##6{%
        \definecolor{DD##1a}{HTML}{##2}%
        \definecolor{DD##1b}{HTML}{##3}%
        \definecolor{DD##1c}{HTML}{##4}%
        \definecolor{DD##1d}{HTML}{##5}%
        \definecolor{DD##1e}{HTML}{##6}%
      }

      \DDpalette{X}{2A3D4D}{1A3146}{46627B}{8AA8C6}{5B7997}
      \DDpalette{Y}{172534}{284258}{557593}{6889AC}{415F7F}
      \DDpalette{Z}{435263}{263B4E}{172B3D}{203853}{3F5E79}
      \DDpalette{W}{36516C}{4D7092}{557FA4}{4B7096}{284762}

      \DDpalette{G}{335339}{2A6238}{4D9F60}{70C985}{7FDA90}
      \DDpalette{B}{36507D}{193664}{224F8B}{4070BC}{3D65B6}
      \DDpalette{O}{90542B}{E18A47}{FFBF90}{E78941}{985924}

      \DDpalette{S}{D9EFFF}{6489AB}{3B638B}{254565}{11263B}

      \def\DDtone##1##2{%
        \colorlet{DDa}{DD##1a!##2}%
        \colorlet{DDb}{DD##1b!##2}%
        \colorlet{DDc}{DD##1c!##2}%
        \colorlet{DDd}{DD##1d!##2}%
        \colorlet{DDe}{DD##1e!##2}%
      }

      \pgfdeclareverticalshading[DDa,DDb,DDc,DDd,DDe]
        {DDbar}{100bp}{%
        color(0bp)=(DDa);
        color(20bp)=(DDb);
        color(50bp)=(DDc);
        color(80bp)=(DDd);
        color(100bp)=(DDe)}

      \pgfdeclareradialshading[DDa,DDb,DDc,DDd,DDe]
        {DDball}{\pgfpoint{-6.5bp}{9.6bp}}{%
        color(0bp)=(DDa);
        color(4.5bp)=(DDb);
        color(9bp)=(DDc);
        color(16bp)=(DDd);
        color(23bp)=(DDe);
        color(31bp)=(DDe!91!DDa);
        color(50bp)=(DDe)}

      \def\DDrod##1##2##3##4##5{%
        \DDtone{##3}{##5}%
        \pgfpointdiff
          {\pgfpointanchor{##1}{center}}
          {\pgfpointanchor{##2}{center}}%
        \pgfgetlastxy{\DDx}{\DDy}%
        \pgfmathsetlengthmacro{\DDlen}
          {veclen(\DDx,\DDy)}%
        \pgfmathsetlengthmacro{\DDwidth}
          {(##4)*\DDunit}%
        \path (##1)--(##2)
          node[midway,sloped,inner sep=0pt,outer sep=0pt]
          {\resizebox{\DDlen}{\DDwidth}
            {\pgfuseshading{DDbar}}};
      }

      \def\DDcells{%
      A/18.6/100/17.9/98/%
      {354/280,373/211,276/275,378/326,
       374/296,357/362,450/301,351/251},%
      B/17.9/97/17.2/85/%
      {671/302,692/236,598/297,697/346,
       685/316,665/380,755/321,659/273},%
      C/17.8/96/17.2/83/%
      {281/558,298/494,205/555,303/605,
       301/568,285/629,375/571,280/522},%
      D/17.7/95/17.1/81/%
      {259/96,276/28,184/89,281/138,
       280/113,264/178,353/120,259/73},%
      E/17.2/82/16.6/59/%
      {588/568,607/507,518/566,612/614,
       603/578,584/637,671/580,579/534},%
      F/17.1/79/16.5/55/%
      {565/123,584/58,495/117,590/164,
       580/140,562/202,648/145,557/100},%
      G/17.0/78/16.5/53/%
      {193/368,208/306,120/364,213/412,
       214/381,199/441,285/385,194/339},%
      H/16.4/50/15.9/15/%
      {490/385,507/325,422/381,512/427,
       506/397,489/455,572/401,484/357}%
      }

      \foreach \ddname/\ra/\ta/\rb/\tb/\ddpts in \DDcells {

        \foreach \xx/\yy [count=\idx from 0] in \ddpts
          \coordinate (\ddname\idx) at (\xx,\yy);

        \foreach \u/\v/\tone in {
          4/5/Z,5/6/X,6/7/Y,7/4/W,4/0/Y}
          {\DDrod{\ddname\u}{\ddname\v}
            {\tone}{.79*\rb}{\tb}}
      }

      \foreach \u/\v/\tone/\w/\t in {
        G6/H2/G/17.6/60,
        F5/H1/B/17.6/61,
        E7/H3/O/17.6/63,
        D6/F2/G/18.2/83,
        D5/G1/B/18.2/83,
        C7/G3/O/18.3/84,
        C6/E2/G/18.3/86,
        B5/E1/B/18.4/86,
        B7/F3/O/18.3/85,
        A6/B2/G/19.1/98,
        A5/C1/B/19.1/98,
        A7/D3/O/19.0/97}
        {\DDrod{\u}{\v}{\tone}{\w}{\t}}

      \foreach \ddname/\ra/\ta/\rb/\tb/\ddpts in \DDcells {

        \DDtone{S}{\tb}
        \foreach \idx in {4,...,7}
          \shade[shading=DDball]
            (\ddname\idx) circle[radius=\rb];

        \foreach \u/\v/\tone in {
          0/1/Z,1/2/X,2/3/Y,3/0/W}
          {\DDrod{\ddname\u}{\ddname\v}
            {\tone}{.79*\ra}{\ta}}

        \DDtone{S}{\ta}
        \foreach \idx in {0,...,3}
          \shade[shading=DDball]
            (\ddname\idx) circle[radius=\ra];
      }

    \end{scope}
  \or 
    \draw[net back] (-4.8,-1.6)--(8,-1.6) (-4.8,-1.6)--(-4.8,4.8)
                     (1.6,-1.6)--(1.6,4.8);
    \draw[net bond] (-4.8,4.8)--(8,4.8)--(8,-1.6)--(4.8,-4.8);
    \draw[net bond] (-8,-4.8) rectangle (4.8,1.6);
    \draw[net bond] (-1.6,-4.8)--(-1.6,1.6);
    \draw[net back] (-8,-4.8)--(-4.8,-1.6) (-1.6,-4.8)--(1.6,-1.6);
    \foreach \cx in {-8,-1.6,4.8}{
      \draw[net bond] (\cx,1.6)--(\cx+3.2,4.8);
      \foreach \cy in {-4.8,1.6}{
        \netSite{\cx}{\cy}
        \netSite{\cx+3.2}{\cy+3.2}
      }
    }
  \fi
\end{tikzpicture}%
}
\setlength{\tabcolsep}{2.3pt}
\renewcommand{\arraystretch}{1.00}
\begin{ruledtabular}
\begin{tabular}{@{}lccccccc@{}}
Lattice & Chain & Square & Hypercubic & Triangular & Honeycomb & Square-octagon & Decorated diamond \\
 & \latticeSketch{1} & \latticeSketch{3} & \latticeSketch{7} & \latticeSketch{4}
 & \latticeSketch{2} & \latticeSketch{5} & \latticeSketch{6} \\
\hline
\(d\) & \(1\) & \(2\) & \(\ge3\) & \(2\) & \(2\) & \(2\) & \(3\) \\
\(q\) & \(2\) & \(4\) & \(2d\) & \(6\) & \(3\) & \(3\) & \(3\) \\
\(R_T\) & \(1\) & unbounded & bounded & bounded & bounded & unbounded & unbounded \\
\(\rho_1''/(R_T\rho_2'')\) & --- & \(-19\) & --- & --- & --- & \(-14\) & \(-14\) \\
\end{tabular}
\end{ruledtabular}
\endgroup
\end{table*}

\lead{\textbf{Microscopic origin of opposite quadratic responses}} Under the perturbation in
\eqref{eq:path} with \(\lambda=\lambda_*\), the excitation energy \(2Jp+2hk\) changes by \(2J(p-\lambda_*k)\delta\). Hence
\begin{equation}
\begin{aligned}
(u^pz^k)'&=-2K(p-\lambda_*k)u^pz^k,\\
(u^pz^k)''&=4K^2(p-\lambda_*k)^2u^pz^k.
\end{aligned}
\label{eq:weight}
\end{equation}
A single flip creates no pair. For an isolated pair, \(p=6\) and \(k=2\). By %
\eqref{eq:slopeweights} and %
\eqref{eq:scales}, \(\lambda_*=3+O(R_T^{-1})\), so the factor \((6-2\lambda_*)^2=O(R_T^{-2})\) suppresses the pair contribution to \(\rho''\). A three-spin path and a four-spin square both break eight bonds [Fig.~%
\ref{fig:excitations}(a)]. Closing a bent path into a square costs only \(2h\). Since \(z_1\to1\), their weights \(u^8z^3\) and \(u^8z^4\) agree to leading order in the cold state, while \((p-\lambda_*k)^2\) tends to \(1\) and \(16\), respectively. In units of \((4K)^2u^8z^3\), the isolated pair and the remainder in %
\eqref{eq:four} each contribute \(O(R_T^{-1})\) to \(\rho''\) by %
\eqref{eq:weak} and %
\eqref{eq:scales}.

Each bond of the square lattice belongs to six three-spin paths and two four-spin squares [Fig.~%
\ref{fig:excitations}(b)]. Counting two bonds per site gives, for a fixed bond \(\langle i,j\rangle\) at finite \(N\),
\[
\begin{aligned}
\rho_N
&=\frac12\langle(1-\sigma_i)(1-\sigma_j)\rangle\\
&=2\frac{
u^6z^2+[6u^8+(N-8)u^{10}]z^3+O(z^4)
}{
1+Nu^4z+O(z^2)
}.
\end{aligned}
\]
At order \(z^3\), the \(N-8\) distant flips cancel all but eight normalization terms from the denominator. For the path, normalization, and square terms, the exponents give \(p-3k=-1,1,-4\), respectively. These factors enter the stationary condition in %
\eqref{eq:slopeweights} linearly and the second-order response quadratically. Thus
\begin{equation}
\begin{aligned}
\frac{\rho''}{(4K)^2u^8z^3}
&=\frac12[6-8u^2+2\cdot16z]+O(R_T^{-1})\\
&=\underbrace{3}_{\text{paths}}
-\underbrace{4u^2}_{\text{normalization}}
+\underbrace{16z}_{\text{squares}}
+O(R_T^{-1}).
\end{aligned}
\label{eq:bondcount}
\end{equation}
The interchange of \(u^2\) and \(z\) preserves the leading correction to \(\lambda_*\). In the normalized second-order response their coefficients differ in both sign and magnitude.

In the cold state \((u_1^2,z_1)\to(0,1)\), leaving only paths and squares at leading order. In the hot state \((u_2^2,z_2)\to(1,0)\), and the six paths cancel six of the eight subtractions. The remaining two arise because both spins on the bond are already down. Hence, as \(R_T\to\infty\),
\begin{equation}
\frac{\rho_\alpha''}{(4K_\alpha)^2u_\alpha^8z_\alpha^3}
\longrightarrow
\begin{cases}
3+16=19,&\alpha=1,\\
3-4=-1,&\alpha=2.
\end{cases}
\label{eq:limits}
\end{equation}

By %
\eqref{eq:scales}, the cold-to-hot ratio of the prefactors in %
\eqref{eq:bondcount} is \(R_T[1+O(R_T^{-1})]\). Using \(z_1=u_2^2+O(R_T^{-1})\), \(u_1^2,z_2=O(R_T^{-1})\), and \(1-u_2^2=(\ln R_T)/R_T+O(R_T^{-1})\), we obtain
\begin{equation}
\begin{aligned}
\frac{\rho_1''}{R_T\rho_2''}
&=\frac{3+16u_2^2}{3-4u_2^2}+O(R_T^{-1})\\
&=-19-60\frac{\ln R_T}{R_T}+O(R_T^{-1}).
\end{aligned}
\label{eq:19}
\end{equation}
The cold-state squares contribute \(16\) and the hot-state normalization contributes \(-4\times19\) to the coefficient \(-60\). Four local coefficients and %
\eqref{eq:weak} thus fix the signs, the limit \(-19\) in Fig.~%
\ref{fig:pair}(c), and the logarithmic correction.

\lead{\textbf{Geometric constraints on temperature ambiguity}}On a lattice of coordination number \(q\), flipping an up spin with exactly two down neighbors to close a three-spin path into a ring restores two bonds and breaks \(q-2\) others. The additional energy cost and relative weight are
\begin{equation}
\Delta E=2J(q-4)+2h,\qquad
\mathrm e^{-\beta\Delta E}=u^{q-4}z.
\label{eq:gap}
\end{equation}
For the hypercubic lattice \(\mathbb Z^d\) (\(q=2d\)) at fixed \(J\) and independently varying positive fields, we prove
\begin{equation}
\sup_{\mathcal X_1=\mathcal X_2}R_T=\infty
\quad\Longleftrightarrow\quad d=2,
\label{eq:dimension}
\end{equation}
where the supremum includes identical states. On the chain \(\mathcal X\) determines both \(T\) and \(h\) (Supplemental Sec.~%
\ref{sec:chain}). For \(d\ge3\), a sequence of matches with \(R_T\to\infty\) would require \(u_1\to0\), \(u_2\to1\) and \(z_2\to0\) by the first two matching conditions. The extra exchange cost \(4J(d-2)\) then suppresses rings in the cold state, leaving the hot-state normalization term unmatched (Supplemental Sec.~%
\ref{sec:criterion}).

The honeycomb and square-octagon lattices have the same \(d=2\) and \(q=3\), yet only the latter admits unbounded temperature ratios (Table~%
\ref{tab:lattices}). The honeycomb lattice has no four-site rings. The square-octagon and decorated diamond lattices each have one per four sites. Using %
\eqref{eq:ends}, we obtain matched pairs on both decorated lattices for every sufficiently large \(R_T\). Closing a ring costs \(2h-2J\), and matching \(\lambda_*\) requires \(z_1/u_1\to9/4\), hence \(h_1/J\to1\) (Supplemental Sec.~%
\ref{sec:ringresponse}).

For these three families, we again count contributions to \(\rho''\), now in units of \((4K)^2u^{3q-4}z^3\). As \(R_T\to\infty\), paths contribute \(q(q-1)/4\) in both states. Matching \(\lambda_*\) fixes the ring contribution at \(q^2\) in the cold state, while normalization contributes \(-q^2/4\) in the hot state. The prefactors have ratio \(R_T[1+O(R_T^{-1})]\), giving (Supplemental Material, %
\eqref{sm:latticecurv})
\begin{equation}
\lim_{R_T\to\infty}
\frac{\rho_1''}{R_T\rho_2''}=-(5q-1).
\label{eq:latticecurv}
\end{equation}
Both decorated lattices thus give \(-14\) despite their different dimensions.

\emph{Acknowledgments.---} Z.Y. is supported by
 funds from the UCAS program of Special Research Assistant, and partly supported by NSFC Grant
No. 12175237.

\emph{AI Use Disclosure.---} GPT-5.6 Sol and GPT-6 Astra assisted with coding, figures, and proofs. The authors take responsibility for the content of this Letter.


\onecolumngrid
\clearpage
\setcounter{section}{0}
\setcounter{subsection}{0}
\setcounter{equation}{0}
\setcounter{secnumdepth}{2}
\renewcommand{\thesection}{S\arabic{section}}
\renewcommand{\thesubsection}{\thesection.\arabic{subsection}}
\makeatletter
\renewcommand{\p@subsection}{}
\makeatother
\renewcommand{\theequation}{S\arabic{equation}}
\renewcommand{\citenumfont}[1]{S#1}
{\centering\large\bfseries Supplemental Material\par}
\smallskip

\section{Expansion coefficients and uniform remainder estimates}
\subsection{Local expansion coefficients}%
\label{sec:coefficients}

The first four square-lattice coefficients~%
\cite{sMeissner2023} determine Eq.~%
\eqref{eq:four}.
\begin{equation}
\begin{aligned}
 c_1&=u^4,\qquad c_2=2u^6-5u^8/2,\qquad c_3=6u^8-16u^{10}+31u^{12}/3,\\
 c_4&=u^8+18u^{10}-85u^{12}+118u^{14}-209u^{16}/4 .
\end{aligned}
\label{sm:coeff}
\end{equation}
For \(5\le k\le14\), \(u^p\) is the lowest power in \(kc_k(u)\).
\begin{center}
\small
\setlength{\tabcolsep}{4pt}
\begin{tabular}{@{}rrp{15.4cm}@{}}
\hline
\(k\)&\(p\)&Coefficients of \(u^p,u^{p+2},u^{p+4},\ldots\) in \(kc_k(u)\)\\
\hline
5&10&\raggedright \(40\) \(215\) \(-2000\) \(4630\) \(-4360\) \(1476\)\tabularnewline
6&10&\raggedright \(12\) \(240\) \(180\) \(-9906\) \(35956\) \(-54864\) \(39120\) \(-10739\)\tabularnewline
7&12&\raggedright \(154\) \(952\) \(-3402\) \(-39648\) \(235263\) \(-529480\) \(601678\) \(-345296\) \(79780\)\tabularnewline
8&12&\raggedright \(48\) \(1072\) \(1556\) \(-31888\) \(-106584\) \(1318320\) \(-4257572\) \(6941360\) \(-6280728\) \(3016320\) \(-601905\)\tabularnewline
9&12&\raggedright \(9\) \(648\) \(4860\) \(-12780\) \(-178074\) \(46008\) \(6225606\) \(-29540952\) \(65970297\) \(-84308880\) \(63360378\) \(-26162604\) \(4595485\)\tabularnewline
10&14&\raggedright \(300\) \(4610\) \(11440\) \(-154800\) \(-660200\) \(3008855\) \(23002660\) \(-178888320\) \(539807424\) \(-923203360\) \(970104620\) \(-623378640\) \(225765120\) \(-35419710\)\tabularnewline
11&14&\raggedright \(88\) \(3410\) \(20504\) \(-37103\) \(-1008568\) \(-762938\) \(24251172\) \(46852949\) \(-937859032\) \(3886195060\) \(-8664845816\) \(12017235835\) \(-10721475160\) \(6017003234\) \(-1940683492\) \(275109858\)\tabularnewline
12&14&\raggedright \(24\) \(1812\) \(22728\) \(39780\) \(-641136\) \(-4604480\) \(12393096\) \(126627276\) \(-175984800\) \(-4096414122\) \(24808991448\) \(-71611284580\) \(126983719152\) \(-148165802076\) \(114849781600\) \(-57208415712\) \(16632107424\) \(-2150537435\)\tabularnewline
13&16&\raggedright \(884\) \(17420\) \(96057\) \(-264316\) \(-4560764\) \(-12547236\) \(135464563\) \(418300012\) \(-2738989994\) \(-13092454752\) \(139790221337\) \(-528714011124\) \(1179700749526\) \(-1738728161092\) \(1751240456836\) \(-1200032234492\) \(537335586710\) \(-142199483764\) \(16901814190\)\tabularnewline
14&16&\raggedright \(308\) \(12096\) \(103208\) \(161504\) \(-3603292\) \(-21809424\) \(18409692\) \(874341188\) \(-29012872\) \(-18965187976\) \(-11003142276\) \(679589028608\) \(-3506605338761\) \(9810169711528\) \(-17896499025916\) \(22582196466676\) \(-20009778552344\) \(12286600342576\) \(-4996478314660\) \(1213387533932\) \(-133452123796\)\tabularnewline
\hline
\end{tabular}
\end{center}

In Fig.~%
\ref{fig:bounds}, the order-14 midpoint error in \(J\chi_T\) is below \(8.18\times10^{-5}\). The lower bound at \(\kb T/J=4.5\) exceeds \(0.2390\), while the upper bounds at \(3.5\) and \(6.5\) are below \(0.2138\) and \(0.1954\), respectively.

\subsection{Uniform remainder estimates}%
\label{sec:uniform}

For fixed \(n,p\), suppose each product of weights of order \(k>n\) in the logarithm has at least \(p\) broken bonds counted with multiplicity. On hypercubic (\(d\ge2\)), honeycomb and triangular lattices, uniformly for \(H>0\),
\begin{equation}
 \partial_K^a\partial_H^b(F-F^{(n)})=O(u^p z^{n+1})
 \qquad(a+b\le3,\quad u^{q-2}z\to0).
\label{sm:uniform}
\end{equation}
On the square lattice each occupied row and column has two or more exits, giving at least \(4\sqrt{k}\) broken bonds~%
\cite{sEllis2016}. Subadditivity and parity allow \(p=10\) for \(n=4\) in Eq.~%
\eqref{eq:weak}.

For \(k>n\), \(\partial_K^a c_k\) vanishes to order at least \(p\) at \(u=0\). Taylor's theorem and \(p\) applications of Markov's inequality~%
\cite{sBorwein1995} to Eq.~%
\eqref{eq:coeffbound} give \(\lvert\partial_K^a c_k\rvert=O(u^p k^{2a+2p-1})\). Summing with weights \((2k)^b z^k\) proves Eq.~%
\eqref{sm:uniform} for \(z\le1/2\).

For \(z\ge1/2\), take \(u\) small. In growing boxes with up boundary the central magnetization decreases to \(M\)~%
\cite{sFortuin1971,sFriedli2017}. Reveal the next layer, the down clusters touching it and their up neighbors. Unless a down cluster reaches the center, the central spin is up or in a smaller domain with up boundary, with mean at least the previous value. The decrease is thus bounded by twice the connection probability, maximal at zero field by FKG~%
\cite{sFortuin1971}.

In a box of \(N\) sites, the connecting cluster's outer cut has at least a fixed multiple of \(N^{1/d}\) edges by its span. After filling holes the cut is minimal, hence connected through common faces whose boundaries generate the cycle space~%
\cite{sTimar2013}. By tree traversal, the number of cuts per starting edge grows at most exponentially with the number of edges. The zero-field Peierls bound contributes a factor \(u\) per edge~%
\cite{sFriedli2017}. Factoring out \(u^p\) and summing over sizes and \(O(N)\) starting edges bounds the decrease by \(O(u^p\ee^{-N^{1/d}})\) for large \(N\) and small \(u\), uniformly in \(z\).

Normalize the denominator of this decrease, a product of reduced partition sums, to one at \((u,z)\). Positivity bounds it by one on \([0,u]\times[0,z]\), so the numerator satisfies the same estimate as the decrease. Both degrees are \(O(N)\). At the corner, the rescaled Markov's inequality and the quotient rule cost \(O(N^2)\) per derivative. Summing over layers gives a finite-box error \(O(u^p)\) through three derivatives.

Fix a sufficiently large box containing all connected supports of at most \(n\) sites through the center~%
\cite{sFernandez2007,sPatel2017}. Marking the center counts all \(k\) marks with multiplicity, so its down-spin probability has coefficient \(kc_k(u)\) at \(z^k\) for \(k\le n\). Subtracting \(\sum_{k=1}^n kc_k(u)z^k\) leaves a numerator divisible by \(u^p z^{n+1}\) over a fixed reduced partition sum bounded below by one. Since \(z\ge1/2\), this controls \(\partial_H(F-F^{(n)})/2\) and its derivatives. Integration to infinite field using both regimes covers \(b=0\).

\section{Matching on the square lattice}
\subsection{Response inequalities and localization}%
\label{sec:localization}

Group spins by unit cell. The local fields \(H\pm qK\) for aligned neighbors determine \(K,H\), excluding degenerate directions. The pressure \(-F\) is strictly convex~%
\cite{sGriffithsRuelle1971}. Strong convexity on compact parameter rectangles~%
\cite{sNakhapetyan1997} (Theorem~1) bounds \(-F_{HH}\) away from zero for bounded positive \(K,H\).

On an oriented bond, the probability of a down spin at the first site and the conditional probability of a second given the first increase with \(z\) by FKG~%
\cite{sFortuin1971}. Setting all other neighbors up bounds the latter below by \(u^{q-2}z/(1+u^{q-2}z)\). Differentiating their product and averaging orientations in Eq.~%
\eqref{eq:rho} gives
\begin{equation}
 z\partial_z\rho\ge\frac{q}{4}u^{q-2}z\,z\partial_z\frac{1-M}{2},
 \qquad \frac{2\rho_H}{qF_{HH}}\ge\frac{u^{q-2}z}{4}.
\label{sm:lower}
\end{equation}
Thus \(\rho_H<0\). On the square lattice (\(q=4\)), Eqs.~%
\eqref{eq:four} and~%
\eqref{eq:slopeweights} give
\begin{equation}
 \begin{aligned}
 \frac{2\rho_H}{qF_{HH}}&=u^2z[1+O(u^2z)],\qquad
 -\frac{qKF_{HH}^2}{8\rho_H}=Ku^2[1+O(u^2z)],\\
 \frac{(3-\lambda_*)F_{HH}}{2\rho_H}&=\frac34+u^2+z+O(u^2z).
 \end{aligned}
\label{sm:matching}
\end{equation}
The first two ratios multiply to \(-KF_{HH}/4\) and fix \(K\rho_H\). The third fixes \(\lambda_*\), making the three matches equivalent to matching \(\X\) by Eqs.~%
\eqref{eq:slopes} and~%
\eqref{eq:dir}. The two relative errors and the additive error remain \(O(u^2z)\) through one derivative by Eq.~%
\eqref{sm:uniform}.

For \(q>2\), suppose the first two ratios in Eq.~%
\eqref{sm:matching} are asymptotic to \(u^{q-2}z\) and \(Ku^2\) as \(u^{q-2}z\to0\). Consider matches with \(R_T\to\infty\). If \(u_1^{q-2}z_1\) stays bounded away from zero along a subsequence, \(K_1,H_1\) remain bounded and \(K_2\to0\). The zero-field path bound~%
\cite{sFriedli2017} and the Griffiths--Hurst--Sherman inequality~%
\cite{sGriffithsHurstSherman1970} then give \((-F_{HH})_2=O(1)\) uniformly in \(H_2\)~%
\cite{sDuminilCopin2016,sDing2023}. Matching forces \((-F_{HH})_1=O(R_T^{-1})\), contradicting strong convexity. Thus \(u_1^{q-2}z_1\to0\). The first match and Eq.~%
\eqref{sm:lower} imply \(u_2^{q-2}z_2\to0\). The second gives \(4(K_1-K_2)=\ln R_T+o(1)\), hence \(u_1,z_2\to0\) and \(u_2\to1\).

\subsection{Existence and uniqueness at fixed large \(R_T\)}%
\label{sec:matchproof}

Restrict the coordinates \(4(K_1-K_2)\), \(2(H_2-H_1)\) and \(z_1\) to the box \([\ln R_T-1,\ln R_T+1]^2\times[1/2,1-1/R_T]\). Here \(u_1^2,z_2=O(R_T^{-1})\) and \(K_\alpha,H_\alpha\) have bounded first derivatives in these coordinates. Matching in Eq.~%
\eqref{sm:matching}, with logarithms taken for the first two ratios, gives
\begin{equation}
 \begin{aligned}
 4(K_1-K_2)&=\ln R_T+O(R_T^{-1}),\\
 2(H_2-H_1)&=\ln R_T+O(R_T^{-1}),\\
 z_1&=u_2^2+z_2-u_1^2+O(R_T^{-1}).
 \end{aligned}
\label{sm:contract}
\end{equation}
The exact remainders, including logarithmic corrections, are \(O(R_T^{-1})\) through one derivative. Since \(u_2^2=\exp[-4(K_1-K_2)/(R_T-1)]\), the last right-hand side equals \(R_T^{-1/(R_T-1)}+O(R_T^{-1})\), asymptotically \((\ln R_T)/R_T\) below the upper face. The Jacobian is \(O(R_T^{-1})\), so the map contracts the box into itself and has a unique fixed point.

Conversely, localization and the first two matches give both differences as \(\ln R_T+o(1)\). Then \(u_1^2,z_2=O(R_T^{-1})\) and the third match forces \(z_1\) into the box, excluding all other pairs. At the fixed point \(z_2=z_1[1+O(R_T^{-1})]/R_T\), giving Eqs.~%
\eqref{eq:scales} and~%
\eqref{eq:fieldscales}.

By Eqs.~%
\eqref{sm:lower} and~%
\eqref{sm:matching}, any state sharing \(\X\) has \(u^2z,Ku^2\to0\), hence \(K<1/8\) or \(K>1/2\). Between two such states in either range, \(u^2z\) stays small by convexity. Rolle's theorem would make each of the first two logarithmic gradients in Eq.~%
\eqref{sm:matching} perpendicular to the joining segment at some point. But \((-4,-2)+o(1)\) and \((1/K-4,0)+o(1)\) are independent even at distinct points since \(\lvert1/K-4\rvert\ge2\). This excludes a third state.

\section{Lattice dependence of temperature ambiguity}%
\label{sec:general}
\subsection{One-dimensional chain}%
\label{sec:chain}

Differentiating the exact chain pressure~%
\cite{sFriedli2017} (Sec.~3.3) gives
\begin{equation}
 \frac{F_{KH}}{F_{HH}}=2\tanh H,\qquad
 \frac{F_{KK}F_{HH}-F_{KH}^2}{F_{HH}^2}
 =\frac{4(1-\tanh^2 H)}{(1+\cosh H/\sqrt{\sinh^2 H+u^2})^2}.
\label{sm:chain}
\end{equation}
The first ratio fixes \(H\). The second then increases strictly with \(u\), so \(\X\) fixes \(K\) as well.

\subsection{Hypercubic lattices in \(d\ge3\) and the honeycomb lattice}%
\label{sec:criterion}

For \(k\ge4\) on \(\mathbb Z^d\) with \(d\ge3\), two exits per occupied coordinate line and the Loomis--Whitney inequality~%
\cite{sEllis2016,sLoomisWhitney1949} give at least \(2dk^{1-1/d}>3q-4\) broken bonds. By parity and subadditivity we may take \(p=3q-2\) in Eq.~%
\eqref{sm:uniform} with \(n=3\). On the honeycomb lattice trees have \(k+2\) broken bonds. For connected sets with cycles, Euler's formula and face lengths of at least six imply at least six broken bonds. Thus \(p=6\) suffices, including products.

Without triangles, each bond extends to \(2(q-1)\) three-spin paths. The \(N-2q\) distant flips leave \(2q\) normalization terms. Counting \(q/2\) bonds per site gives
\begin{equation}
 \rho=\frac{q}{2}u^{2q-2}z^2+[q(q-1)-q^2u^2]u^{3q-4}z^3+O(u^p z^4).
\label{sm:path}
\end{equation}
With \(-F_{HH}=4u^qz[1+O(u^{q-2}z)]\), Eq.~%
\eqref{sm:path} gives the two asymptotics required in Sec.~%
\ref{sec:localization}. Applying \([\partial_K-(q-1)\partial_H]/2\) multiplies the pair, path and normalization terms by \(0,1,-1\), giving
\begin{equation}
 \frac{(q-1-\lambda_*)F_{HH}}{2\rho_H}=\frac{q-1}{q}+u^2+O(u^{p-3q+4}z).
\label{sm:noring}
\end{equation}
By localization the error vanishes on both lattices, but the two limits differ by one, contradicting matching.

\subsection{Triangular lattice}%
\label{sec:triangle}

Four or more sites occupy at least seven lines in total. Collinear sites meet at least four lines in each other direction. Otherwise each direction needs two lines and a \(2\times2\) array needs three in the third. Thus \(p=14\) suffices for \(n=3\), even for products since one, two and three sites require at least \(6,10,12\) exits.

A bond belongs to two triangles and six open three-spin paths. The \(N-10\) distant flips leave ten normalization subtractions. Hence the \(z^3\) term of \(\rho\) is \(3(2u^{12}+6u^{14}-10u^{16})z^3\), giving
\begin{equation}
 \frac{\rho_K-5\rho_H}{2}=(18u^{12}+18u^{14}+30u^{16})z^3+O(u^{14}z^4).
\label{sm:triangle}
\end{equation}
The first two ratios in Eq.~%
\eqref{sm:matching} are \(u^4z\) and \(Ku^2\) up to relative errors \(O(u^2z)\). By localization and Eq.~%
\eqref{sm:triangle}, the left side of Eq.~%
\eqref{sm:noring} grows as \(1/(2u_1^2)\) in the cold state but tends to \(11/6\) in the hot state.

\subsection{Square-octagon and decorated diamond lattices}%
\label{sec:ringresponse}

Replace each vertex by a four-site ring with one original bond per corner, preserving cyclic order on the square lattice and the same bond ordering on both diamond sublattices. For \(q=3\) the leading match is \(u_1z_1=u_2z_2\). In the box of Sec.~%
\ref{sec:matchproof}, center \(2(H_2-H_1)\) at \((\ln R_T)/2\) and replace \(z_1\) by \(z_1/u_1\in[2,5/2]\). Then \(u_1^2,z_2\) are of order \(R_T^{-1}\).

A cycle spanning rings needs at least four external bonds and eight sites. For \(5\le k\le7\) each component has at most one cycle, so \(p\ge k\). For \(k\ge8\), \(p+k\) is even and exceeds \(k\). Hence \(p+k\ge10\) for \(k\ge5\), including products. Only a ring attains \(p+k=8\) at \(k=4\). Equation~%
\eqref{eq:ends} bounds the cold and hot tails after orders 9 and 4 by \(O(z_1^{10})\) and \(O(z_2^5)\) through three derivatives. Thus the omitted terms in \(\rho\) are \(O(u^5z^3/R_T)\) through two derivatives.

Counting four pairs per ring and one ring per four sites adds \(u^4z^4\) to the cubic truncation in Eq.~%
\eqref{sm:path}. Thus
\begin{equation}
 \begin{aligned}
 \rho&=\frac{3}{2}u^4z^2+(6-9u^2)u^5z^3+u^4z^4+O(u^5z^3/R_T),\\
 \frac{(2-\lambda_*)F_{HH}}{2\rho_H}&=\frac{2}{3}+u^2+\frac{4z}{9u}+O(R_T^{-1}).
 \end{aligned}
\label{sm:ring}
\end{equation}
The first two ratios in Eq.~%
\eqref{sm:matching} are \(uz\) and \(Ku^2\) to relative order \(O(R_T^{-1})\), so the first two coordinates lie within \(O(R_T^{-1})\) of their centers. Equation~%
\eqref{sm:ring} gives
\[
 \frac{z_1}{u_1}=\frac94(u_2^2-u_1^2)+\frac{z_2}{u_2}+O(R_T^{-1}).
\]
The limit \(9/4\) lies inside \([2,5/2]\). As in Eq.~%
\eqref{sm:contract}, the errors remain \(O(R_T^{-1})\) through one derivative. The map thus contracts the box into itself for large \(R_T\), yielding matches with \(h_1/J\to1\).

Since \(2-\lambda_*=O(uz)\), the squared factors in Eq.~%
\eqref{eq:weight} are \(1,1,16\) for paths, normalization and rings up to \(O(R_T^{-1})\). The isolated pair contributes only \(3(2-\lambda_*)^2/(2uz)=O(R_T^{-1})\). Hence
\begin{equation}
 \frac{\rho''}{(4K)^2u^5z^3}=\frac{3}{2}-\frac{9}{4}u^2+4\frac{z}{u}+O(R_T^{-1}).
\label{sm:latticecurv}
\end{equation}
The cold and hot limits are \(21/2\) and \(-3/4\). Since \(u^5z^3=u^2(uz)^3\), matching gives a prefactor ratio \(R_T[1+O(R_T^{-1})]\) and a scaled limit of \(-14\). Together with Eq.~%
\eqref{eq:limits} this proves Eq.~%
\eqref{eq:latticecurv}.

\begingroup
\makeatletter
\let\thebibliography\NAT@thebibliography
\let\endthebibliography\endNAT@thebibliography
\let\@bibsetup\NATx@bibsetnum
\makeatother
\renewcommand{\bibsection}{\section*{Supplemental References}}
\renewcommand{\bibnumfmt}[1]{[S#1]}

\endgroup

\end{document}